\documentclass[%
 reprint,
 amsmath,amssymb,
 aps,nofootinbib,
 superscriptaddress
]{revtex4-2}
\usepackage{dsfont}
\usepackage{graphicx}
\usepackage{dcolumn}
\usepackage{bm}
\usepackage{xcolor}
\usepackage{epsfig}
\usepackage{hyperref}
\usepackage{natbib}
\usepackage{float}
\usepackage{footmisc}
\usepackage{slashed}
\usepackage{aas_macros}
\usepackage{orcidlink}
\usepackage{pifont}
\definecolor{lightred}{rgb}{1,0.5,0.5}
\definecolor{lightgreen}{rgb}{0.5,1,0.5}
\definecolor{lightblue}{rgb}{0.5,0.5,1}
\definecolor{lightcyan}{rgb}{0.5,0.75,0.75}
\definecolor{lightmagenta}{rgb}{0.75,0.5,0.75}
\definecolor{customgreen}{rgb}{0.494,1,0.502}

\newcommand{\eV}{\mathinner{\mathrm{eV}}}
\newcommand{\keV}{\mathinner{\mathrm{keV}}}
\newcommand{\MeV}{\mathinner{\mathrm{MeV}}}
\newcommand{\GeV}{\mathinner{\mathrm{GeV}}}
\newcommand{\TeV}{\mathinner{\mathrm{TeV}}}
\newcommand{\PeV}{\mathinner{\mathrm{PeV}}}

\begin{document}

\title{Dark Matter Annihilation Bursts from Compact Objects}

\author{Ngan H.~Nguyen \orcidlink{0000-0002-8820-4184}}
\email{nhnguyen@ou.edu}
\affiliation{William H.~Miller III Department of Physics and Astronomy, Johns Hopkins University, Baltimore, Maryland, 21218, USA}
\affiliation{Homer L. Dodge Department of
Physics and Astronomy, University of Oklahoma, Norman, OK 73019, USA}

\author{Erwin H.~Tanin \orcidlink{0000-0002-3204-0969}}
\email{ehtanin@berkeley.edu}
\affiliation{Department of Physics, University of California Berkeley}
\affiliation{School of Physics and Astronomy, University of Minnesota}
\affiliation{Leinweber Institute for Theoretical Physics at Stanford, Department of Physics, Stanford University, Stanford, California 94305, USA}

\begin{abstract}
    Dark matter captured by white dwarfs and neutron stars is commonly assumed either to annihilate steadily or to collapse into a black hole. We study the regime in between, in which the dark matter accumulates until it becomes self-gravitating, then collapses and annihilates in a burst before a black hole forms. If the annihilation produces long-lived mediators that decay into photons or neutrinos, the bursts become potentially observable. White dwarfs produce rare, bright bursts with durations and energies that existing transient searches do not cover, motivating broad, model-agnostic searches in the time domain, especially toward the Galactic Center. Neutron stars instead produce frequent, weak bursts that add up to a nearly steady flux, with the same time-average as in capture-annihilation equilibrium. Hence, Galactic Center searches previously interpreted under the equilibrium assumption also probe annihilation cross sections far below the equilibrium threshold. 
\end{abstract}

\maketitle
\tableofcontents

\newpage

\section{Introduction}

White dwarfs (WDs) and neutron stars (NSs) are well established as powerful probes of dark matter (DM) \cite{Goldman:1989nd,Kouvaris:2010vv, McDermott:2011jp,Baryakhtar:2017dbj,Kouvaris:2007ay,Bell:2020jou,Raj:2017wrv,Janish:2019nkk,Graham:2018efk,Graham:2015apa,Acevedo:2019gre,Bell:2021fye,Dasgupta:2019juq,Ebadi:2024oaq,Chang:2023quo,Ebadi:2025umm,Bell:2013xk,Garani:2018kkd,Bhattacharjee:2025iip,Acevedo:2023xnu}. Their high densities make scattering and capture efficient, even for DM scattering cross sections well below the reach of  terrestrial direct-detection experiments. The subsequent evolution of the captured DM population depends on how efficiently it annihilates. If annihilation is fast, capture and annihilation reach equilibrium, producing steady anomalous heating or a persistent flux of escaping annihilation products. If annihilation is negligible, as for asymmetric DM, the captured population can instead accumulate until it becomes self-gravitating. It then collapses and forms a black hole (BH), potentially destroying its host through accretion or triggering a thermonuclear runaway.

In this work, we investigate the intermediate regime between capture-annihilation equilibrium and BH formation. Here annihilation is initially too slow to deplete the DM appreciably, allowing it to accumulate until it becomes self-gravitating. As the DM collapses, its increasing density enhances annihilation, which can consume the DM before it reaches its Schwarzschild radius. The accumulated DM rest-mass energy is then released in a short burst. Starting from the BH-forming regime and gradually increasing the annihilation cross-section, we find a broad window in which the collapse ends in an annihilation burst rather than a BH, before steady capture-annihilation equilibrium becomes possible. For ultraheavy DM, the burst window spans tens of orders of magnitude in annihilation cross section, extending well below the unitarity bound.

The sequence is thus capture, thermalization, self-gravitating collapse, and explosive annihilation. Unlike in the BH scenario, the host star survives, and the process repeats. Each compact object thereby becomes a source of recurrent bursts. The recurrence time is set by the time needed to capture the critical mass for self-gravitation and the burst duration is set by the final collapse dynamics. If the DM annihilates into long-lived, feebly interacting mediators, the released energy can emerge from the star \cite{Batell:2009zp}. Subsequent mediator decays into photons or neutrinos produce observable transients. The burst signals trace the Galactic distribution of compact objects and of DM, favoring the inner Galaxy.

The distinguishing feature of this scenario is the temporal structure of the resulting signals. Averaged over many cycles, each star's annihilation luminosity is fixed by its DM capture rate, as for the steady signals studied in, e.g., Refs.~\cite{Batell:2009zp,Bell:2011sn,Leane:2017vag,Leane:2021ihh,Bell:2021pyy}. Here, however, DM accumulated over millions to billions of years is released over seconds, days, or longer. The peak luminosity is therefore enhanced relative to steady annihilation by approximately the ratio of the recurrence time to the burst duration. Rare, bright flashes of this kind are much easier to separate from steady astrophysical backgrounds than a faint persistent flux. Even a burst lasting longer than a decade-long observing campaign appears as an enhanced persistent source while it is active, without increasing the population's time-averaged energy output.

WDs tend to produce rare, energetic bursts that can be individually resolved, whereas NSs produce more frequent, weaker bursts whose aggregate appears approximately steady. This mechanism motivates complementary transient and diffuse searches in gamma-rays and neutrinos. The WD signal adds to a growing set of proposed time-domain signatures of physics beyond the Standard Model, including macroscopic DM collisions, primordial BH evaporation, and the destruction of compact stars triggered by captured DM \cite{Graham:2015apa,Graham:2018efk,Janish:2019nkk}. Together, these possibilities motivate systematic searches across transient durations, occurrence rates, and photon energies, extending indirect detection beyond persistent signals \cite{Kaplan:2024dsn}.

This paper is organized as follows. In Sec.~\ref{s:burstmechanism}, we discuss the burst mechanism and identify the conditions for capture, thermalization, self-gravitating collapse, and annihilation before black-hole formation. In Sec.~\ref{s:burstproperties}, we derive the properties of the bursts individually and at the population level, and discuss the effects of crystallization in a white dwarf and pairing in neutron-star matter. In Sec.~\ref{s:detectionprospects}, we assess the prospects for individual-burst and stochastic searches, and discuss signatures in the host star. We conclude in Sec.~\ref{s:conclusion}. The appendices discuss the burst light curve, present an illustrative particle model, and a comparison of capture, thermalization, and annihilation-flux estimates with previous work.

\begin{figure*}[t!]
    \centering
    \includegraphics[width=\linewidth]{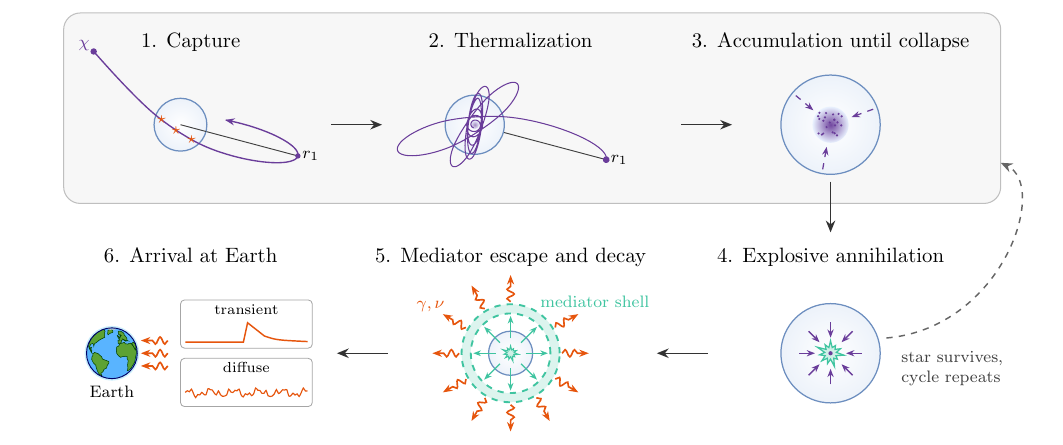}
    \caption{Chronology of dark matter captured in a white dwarf or a neutron star. The boxed panels 1-3 show the familiar dynamics where dark matter scatters off stellar matter, becomes bound on orbits that shrink over time, and accumulates in the stellar core. This accumulation is often assumed to end in capture-annihilation equilibrium or in black-hole formation. Panels 4-6 show the scenario we consider instead. Once the accumulated dark matter becomes self-gravitating, it collapses and annihilates in an explosive burst. The burst releases mediators that escape and decay into photons or neutrinos, which reach the Earth as a resolvable transient or a diffuse background from many stars. The star survives, and the cycle repeats.  }
    \label{fig:chronology}
\end{figure*}

\section{Burst Mechanism}

\label{s:burstmechanism}

The proposed mechanism is summarized in Fig.~\ref{fig:chronology}.
\begin{enumerate}
    \item \textit{Capture.} DM particles scatter off stellar matter, lose sufficient energy, and become gravitationally bound to the star.
    \item \textit{Thermalization.} Subsequent scatterings drain the captured particles' orbital energy until they equilibrate with the stellar core and settle into a compact Boltzmann distribution.
    \item \textit{Accumulation until collapse.} If annihilation is initially inefficient, the thermal blob of settled DM grows until its mass becomes comparable to the stellar mass enclosed within its radius. The blob then becomes self-gravitating. Because a self-gravitating system has negative heat capacity, further energy loss through scattering causes it to contract and heat up, leading to a runaway collapse. 
    \item \textit{Explosive annihilation.} Contraction increases the DM density and hence its annihilation rate. For a broad range of annihilation cross sections, the blob annihilates away before reaching its Schwarzschild radius. We assume the annihilation produces long-lived, feebly interacting mediators $\phi$.
    \item \textit{Escape and decay.} These mediators escape the star and decay into photons or neutrinos, producing a burst potentially observable at Earth.
    \item \textit{Arrival at Earth.} Depending on the burst fluence, duration, and rate, the signals appear as individually resolvable transients or as a steady stochastic signal.
\end{enumerate}
Provided that the host star survives the burst, capture and thermalization replenish the DM population and the accumulation-collapse-annihilation cycle repeats. Below, we discuss each stage of the mechanism and determine the conditions under which it proceeds as described. Throughout, we assume DM $\chi$ of mass $m_\chi$ that is symmetric, \textit{i.e.}, has equal abundance of $\chi$ and $\bar{\chi}$. The mediator $\phi$ has mass $m_\phi\ll m_\chi$ and decays into either photons or neutrinos.

\subsection{Capture, Thermalization, and Collapse}

\label{ss:capturethermalizationcollapse}

\subsubsection{Capture}
\label{sss:capture}

We consider DM capture by a compact object of mass $M_\star$, radius $R_\star$, escape velocity $v_{\rm esc}=\sqrt{2GM_\star/R_\star}$, central density $\rho_\star$, core temperature $T_\star$, and age $t_\star$. The star is made of targets of mass $m_T$ moving with typical speed $v_T$. In an NS we take these targets to be degenerate nucleons with $m_T=m_n=1\GeV$. At $\rho_\star=8\times 10^{14}\text{ g/cm}^3$, the neutron (proton) Fermi velocity is $v_T=v_F\sim 0.5~(0.2)$. In a carbon-oxygen WD, the targets are nuclei with $m_T\sim 14\GeV$ and thermal speed $v_T=\sqrt{3T_\star/m_T}$, which is $\sim 3\times 10^{-4}$ for $T_\star\sim 0.3\keV$.

As we shall see, our signals are dominated by the inner Galaxy, so we adopt stellar benchmarks representative of the population in the nuclear star cluster, which is mostly old and metal-rich. We assume an NS with $M_{\star}=1.4M_\odot$ $R_{\star}=12\text{ km}$, $\rho_{\star}=8\times 10^{14}\text{ g/cm}^3$, and $v_{\rm esc}=0.6$ \cite{Akmal:1998cf}. We assume a C/O WD with $M_{\star}=0.6M_\odot$, $R_{\star}=9000\text{ km}$, $\rho_{\star}=3\times 10^6\text{ g/}\text{cm}^3$, and $v_{\rm esc}\sim 0.01$ \cite{Kepler:2006ns}. We take $t_\star=10\text{ Gyr}$ and treat $T_*$ as a free parameter because it depends on the star's cooling and heating history. Representative values are $T_\star=0.3 \keV$ for WDs, $T_\star=1\eV$ for isolated NSs \cite{Page:2004fy}, and $T_\star=1\keV$ for NSs with sustained heating \cite{Reisenegger:1994be, Potekhin:1997mn,Tanin:2026crp}.

Much of the parameter space of interest lies in the regime where the DM  is heavy, e.g., $m_\chi \gg m_T$, and scatters multiple times in a single transit inside the star \cite{Bramante:2017xlb, Ebadi:2026umu, Ebadi:2021cte}. In the limit of many scatterings, a DM particle experiences a drag force inside the star\footnote{The cross section that determines the number of collisions is different from the one that sets the rate of momentum transfer, and nucleons and nuclei have number densities that differ by a factor of $A$, $n_n=An_A$. To avoid these common sources of confusion, we give $F_{\rm drag}$ directly rather than splitting it into a density and an effective cross section; see Appendix.~\ref{a:captureandthermalizationrates}.}
\begin{align}
    F_{\rm drag}(v)\sim c_{\rm drag}(v)\rho_\star\sigma_{\chi n}v^2\,,
\end{align}
where $v$ is the DM speed inside the star. 

For the WD,
\begin{align}
    c_{\rm drag}^{(\rm WD)}(v)\sim\begin{cases}
        \text{max}(A^4v_{\rm coh}^4/v^4,1), &v\gtrsim v_{\rm coh}\,,\\
        A^4\text{ max}(1,v_T/v), &v\lesssim v_{\rm coh}\,.
    \end{cases}
\end{align}
At $T_\star= 0.3\keV$, the WD core is close to its melting point. We treat it as a fluid here and discuss crystallization in Sec.~\ref{ss:crystalandpairing}. The factor $A^4\sim 4\times 10^4$ accounts for an $A^2$ from the coherent sum of nucleon amplitudes and another $A^2$ from the enlarged phase space (higher maximum momentum transfer $q_{\rm max}\approx 2Am_n v$). At $v\gtrsim v_{\rm coh}=5\times 10^{-3}$ the coherent contribution is gradually suppressed by the nuclear form factor, until scattering off individual nucleons takes over at $v\sim Av_{\rm coh}=0.07$.\footnote{For incoherent scattering, the cross-section per nucleus is $A\sigma_{\chi n}$ but the number of nuclei is $\rho_\star/(Am_n)$, so the factors of $A$ cancel.} 

For the NS,\footnote{While neutrons in a neutron star are degenerate, in cases we consider the momentum transfer in a DM scattering is $\sim m_nv_{\rm rel}\sim m_nv_F$, which is comparable to the neutron's Fermi momentum, even when the DM is moving slowly. Thus Pauli blocking amounts to at most  an $\mathcal{O}(1)$ factor.}
\begin{align}
    c_{\rm drag}^{(\rm NS)}(v)\sim \begin{cases}
    \text{max}(1,v_F/v), &v\gtrsim v_\Delta\,,\\
    0.03 v_F/v, &v\lesssim v_\Delta\,.
    \end{cases}
\end{align}
Nucleons in old NS matter are likely to form Cooper pairs \cite{Sedrakian:2018ydt,Yakovlev:1999sk,Bertoni:2013bsa}. The core density of our benchmark NS corresponds to about $3n_0$, where $n_0=0.16\text{ fm}^{-3}$ is the nuclear saturation density. At that density neutrons are expected to pair with an energy gap $\Delta\sim 0.1\MeV$, while the proton gap is expected to close above $\sim 2n_0$ \cite{Baldo:2007jx,Sedrakian:2018ydt}. A DM particle of speed $v$ transfers at most $\sim 2p_Fv$ of energy per collision, so it cannot break pairs when $v\lesssim v_\Delta=\Delta/p_F=2\times 10^{-4}$, where $p_F\sim 500\MeV$. Below $v_\Delta$, only protons contribute to drag, and $c_{\rm drag}$ is smaller by a factor of $n_pv_{F,p}/(n_nv_{F,n})\sim 0.03$, where the proton fraction is $n_p/n_n\sim 0.07$. The NS core may also be fully gapped. We discuss that possibility in Sec.~\ref{ss:crystalandpairing}.

Consider an incoming DM particle with velocity $v$ far from the star. The star's gravity accelerates it to $v_{\rm esc}$ and capture requires the energy lost in one transit $\sim F_{\rm drag}(v_{\rm esc})R_\star$ to exceed the particle's positive incoming energy at infinity, $m_\chi v^2/2$. Sufficiently slow particles with $v^2\lesssim v_{\rm cap}^2= v_{\rm esc}^2 [\tau\times m_T/m_\chi]$ get captured, where $\tau=c_{\rm drag}(v_{\rm esc})\rho_\star\sigma_{\chi n}R_\star/m_T$ is the scattering optical depth of the star. When $v_{\rm cap}$ is greater than the local DM velocity dispersion $\sigma_v$, essentially all transiting DM particles are captured, and the capture rate is geometrical, $\Gamma_{\rm cap}^{\rm (geo)}\sim(\rho_{\rm DM}/m_\chi)\sigma_v\pi R_\star^2(v_{\rm esc}^2/\sigma_v^2)$. The factor $v_{\rm esc}^2/\sigma_v^2$ accounts for gravitational focusing in the limit $v_{\rm esc}\gg \sigma_v$, which holds for both WDs and NSs. Capture is geometric for the WD[NS] when $\sigma_{\chi n}$ exceeds $\sigma_{\chi n}^{\rm geo}=(\sigma_v^2/v_{\rm esc}^2)[m_\chi/(c_{\rm drag}(v_{\rm esc})\rho_\star R_\star)]=5\times 10^{-39}[5\times 10^{-45}]\text{ cm}^2(m_\chi/\PeV)$. When $v_{\rm cap}\ll \sigma_v$, only the slow tail of the velocity distribution is captured, and the capture rate scales as  $\int_0^{v_{\rm cap}} d^3v\times f(v)v(v_{\rm esc}^2/v^2)\propto v_{\rm cap}^2$, where we assume that $f(v)$ is Maxwellian and hence $v$-independent for $v\ll \sigma_v$. The capture rate is the geometrical capture rate weighted by the phase-space fraction $v_{\rm cap}^2/\sigma_v^2=\tau m_T v_{\rm esc}^2/m_\chi\sigma_v^2$. We therefore write the DM capture rate as
\begin{align}
    \Gamma_{\rm cap}\sim f_{\rm cap}\frac{\rho_{\rm DM}}{m_\chi}\sigma_v\pi R_\star^2\frac{v_{\rm esc}^2}{\sigma_v^2} \label{eq:Gammacap}
\end{align}
So far $f_{\rm cap}\sim \text{min}\left[1,\tau m_Tv_{\rm esc}^2/m_\chi\sigma_v^2\right]$. This expression was derived for multiple scattering, $\tau\gtrsim 1$, but the same expression holds in part of the $\tau\lesssim 1$ regime. In that case, the scattering probability per transit is $\sim \tau$, and the fraction of particles slow enough to be captured by one scattering is $\sim m_Tv_{\rm esc}^2/(m_\chi\sigma_v^2)$. Their product, incidentally, reproduces $f_{\rm cap}=\tau m_T v_{\rm esc}^2/m_\chi\sigma_v^2$. However, a particle that does not scatter is never captured, so the $f_{\rm cap}$ cannot exceed $\tau$. When $m_T v_{\rm esc}^2/m_\chi\sigma_v^2\gtrsim 1$, every DM particle that scatters is captured, so $f_{\rm cap}$ saturates at $\sim\tau$ even when $\tau m_T v_{\rm esc}^2/m_\chi\sigma_v^2\gtrsim 1$. Combining all cases,
\begin{align}
    f_{\rm cap}\sim\text{min}\left[1,\tau,\tau \frac{m_Tv_{\rm esc}^2}{m_\chi\sigma_v^2}\right]\,,
\end{align}
where, again, $\tau=c_{\rm drag}(v_{\rm esc})\rho_\star\sigma_{\chi n}R_\star/m_T$. This simple $f_{\rm cap}$ makes the parametric dependence explicit, and it agrees within a factor of a few with the capture rate of \cite{Bramante:2017xlb}, which integrates over the DM velocity distribution. For our numerical results below, we use the capture rate of \cite{Bramante:2017xlb}, including its $\mathcal{O}(1)$ factors.

\subsubsection{Thermalization}

After capture, the DM continues to scatter off stellar matter until it reaches thermal equilibrium with the stellar core at temperature $T_\star$. It then settles into a Boltzmann distribution, $\rho_\chi\propto e^{-m_\chi \Phi/T_\star}$, in the core's gravitational potential $\Phi(r)=(2\pi/3)G\rho_*r^2+\text{const.}$, \footnote{In an NS, general relativity modifies the equilibrium density profile by an $\mathcal{O}(1)$ factor that depends on the star's equation of state. For simplicity, we neglect it here.}
\begin{align}
    \rho_{\chi,\rm th}(r)=\frac{M_\chi}{\pi^{3/2} r_{\rm th}^3}e^{-r^2/r_{\rm th}^2},\quad r_{\rm th}= \sqrt{\frac{3T_\star/m_\chi}{2\pi G\rho_\star}}\,,\label{eq:eqprofile}
\end{align}
where $M_\chi$ is the total thermalized DM mass. Reaching this thermal distribution can take a long time. We split the thermalization time into two stages:
\begin{align}
    t_{\rm th}=t_{r_1\rightarrow R_\star}+t_{R_\star\rightarrow r_{\rm th}}\,.
\end{align}
The first is the decay of the initial bound orbit, with apastron $r_1\gg R_\star$, until the orbit lies within the star. The second is the subsequent relaxation inside the star down to $r_{\rm th}$.

\textit{Thermalization 1: Orbital decay outside the star.---}When the energy lost in the first transit $F_{\rm drag}R_\star$ is enough to bring the DM into a bound orbit, $\gtrsim m_\chi \sigma_v^2$, but $\ll  m_\chi v_{\rm esc}^2$, the particle becomes bound on a nearly radial orbit with apastron $r_1\gg R_\star$, which can be estimated with $GMm_\chi/r_1\sim F_{\rm drag}(v_{\rm esc})R_\star$.\footnote{When $\sigma_{\chi n}\gtrsim m_\chi/[c_{\rm drag}(v_{\rm esc})\rho_\star R_\star]$,  the Thermalization 1 stage is absent because the particle is then stopped during its first transit. However such a large cross section is ruled out by direct detection constraints, \textit{e.g.}, from LZ.} After multiple passages, the DM orbit eventually falls within the star. The time it takes to reach this point is dominated by the period of the initial orbit
\begin{align}
    t_{r_1\rightarrow R_\star}\sim \sqrt{\frac{r_1^3}{GM_\star}}\sim \frac{R_\star}{v_{\rm esc}}\left(\frac{m_\chi}{c_{\rm drag}(v_{\rm esc})\rho_\star \sigma_{\chi n}R_\star}\right)^{3/2}\,.
\end{align}

\textit{Thermalization 2: Relaxation inside the star.---}Once the orbit is contained within the star, the orbital period is fixed at $\sim R_\star/v_{\rm esc}$, and the particle's kinetic energy decays as $d(m_\chi v^2/2)/dt\sim -F_{\rm drag}(v)v$ from $\sim m_\chi v_{\rm esc}^2/2$ to $\sim T_\star$. The decay through each $e$-fold in $v$ occurs on a timescale 
\begin{align}
    t_{\rm drag}(v)\sim \frac{m_\chi v}{F_{\rm drag}(v)}\,.
    \label{eq:tdrag}
\end{align}
The total thermalization time within the star is 
\begin{align}
    t_{R_\star\rightarrow r_{\rm th}}\sim \int_{v_{\rm th}}^{v_{\rm esc}}\frac{dv}{v}t_{\rm drag}(v)\,,
\end{align}
with $v_{\rm th}=\sqrt{3T_\star/m_\chi}$. In all cases we consider, we find that thermalization 1 takes longer than thermalization 2, $t_{r_1\rightarrow R_*}\gg t_{R_*\rightarrow r_{\rm th}}$, and so $t_{\rm th}\approx t_{r_1\rightarrow R_\star}$.

\subsubsection{Accumulation and Self-Gravitating Collapse}

On timescales longer than the thermalization time $t_{\rm th}$, the number of particles in the thermalized blob $N_\chi$ (counting both particles and antiparticles) evolves as
\begin{align}
    \dot{N}_\chi=\Gamma_{\rm cap}-\frac{\left<\sigma v\right>_{\rm ann}}{2(2\pi)^{3/2}r_{\rm th}^3}N_\chi^2\,.
\end{align}
When annihilation is negligible the number of captured DM particles grows linearly as $N_\chi=\Gamma_{\rm cap}t$. The captured DM blob becomes self-gravitating after a time $t_{\rm sg}$ when its mass is comparable to the baryonic mass inside its thermal radius, $M_\chi^{\rm sg}$,
\begin{align}
    M_\chi^{\rm sg}\sim \rho_\star\frac{4\pi r_{\rm th}^3}{3},\quad t_{\rm sg}\equiv \frac{M_\chi^{\rm sg}/m_\chi}{\Gamma_{\rm cap}}\,.
\end{align}

We focus on the regime where $t_{\rm th}\lesssim t_{\rm sg}\lesssim t_\star$. In general, capture and thermalization occur concurrently. The first inequality allows us to neglect the delay between capture of a particle and its settling into the thermal profile, and the second inequality ensures that self-gravitation is reached within the age of the star. In the $t_{\rm sg}\lesssim t_{\rm th}$ regime, most of the captured DM population has not yet settled into the Gaussian thermal-equilibrium profile, Eq.~\eqref{eq:eqprofile}. This regime may also be viable, but it requires a non-equilibrium treatment of the orbital evolution, annihilation, and self-gravity, which we leave for future work.

If $M_\chi^{\rm sg}\gtrsim M_\chi^{\rm cap=ann}\sim 5.6 m_\chi\sqrt{\Gamma_{\rm cap}r_{\rm th}^3/\left<\sigma v\right>_{\rm ann}}$ then the DM blob saturates at an equilibrium, where DM is captured and annihilated at a steady rate, without ever reaching $M_\chi^{\rm sg}$. We require instead that $M_\chi^{\rm sg}\ll M_\chi^{\rm cap=ann}$. This amounts to an upper bound on the annihilation cross section
\begin{align}
    \left<\sigma v\right>_{\rm ann}&\ll \left<\sigma v\right>_{\rm ann}^{\rm cap=ann}\nonumber\\
    &\approx 5.5\frac{G^{3/2}\Gamma_{\rm cap}m_\chi^{7/2}}{\rho_\star^{1/2}T_\star^{3/2}}\,.  \quad \text{(self-gravitation)}
\end{align}
As the core temperature $T_\star$ decreases with time, the ratio $M_\chi^{\rm sg}/M_\chi^{\rm cap=ann}$ scales as $\propto T_\star^{3/4}$. A young, hot star can therefore begin in capture-annihilation equilibrium ($M_\chi^{\rm sg}\gtrsim M_\chi^{\rm cap=ann}$) and later switch to bursting  ($M_\chi^{\rm sg}\lesssim M_\chi^{\rm cap=ann}$) once it has cooled sufficiently. For simplicity we treat $T_\star$ as constant over one accumulation time, assuming $t_{\rm sg}\ll |d\ln T_\star/dt|^{-1}$. A more complete treatment would include a cooling model, $T_\star(t)$.

Once the DM blob becomes self-gravitating, it collapses gravothermally as thermal pressure support is relieved through scattering energy loss. The collapse is brief compared with the accumulation time, $t_{\rm drag}\ll t_{\rm sg}$, so further capture during collapse is negligible. The blob therefore retains approximately its initial mass, $M_\chi^{\rm sg}$, while its radius shrinks, until annihilation becomes important. Throughout the viable parameter space, the drag time is much longer than the dynamical time during the self-gravitating phase, $t_{\rm drag}\gg t_{\rm dyn}\sim (G\rho_\chi)^{-1/2}$. The blob therefore stays close to virial equilibrium and its radius $r_\chi$ shrinks quasistatically on the drag timescale $r_\chi/|\dot{r}_\chi|\sim t_{\rm drag}$ given in Eq.~\eqref{eq:tdrag} with $v\sim \sqrt{GM_\chi^{\rm sg}/r_\chi}$.

Up to this point, the evolution follows the same sequence as in scenarios where captured asymmetric DM collapses into a BH \cite{Janish:2019nkk,Acevedo:2019gre}. However, note that several aspects of this chronology, notably the thermalization time, are treated differently across the literature. We compare them in Appendix~\ref{a:captureandthermalizationrates}. The distinguishing feature of the present scenario is what happens next: annihilation becomes efficient enough to deplete the collapsing blob before it reaches its Schwarzschild radius.

\subsection{Explosive Annihilation into Mediators}
\label{ss:explosiveannihilation}

During the collapse, the $s$-wave annihilation rate per particle grows as
$\Gamma_{\rm ann}(r_\chi)=\Gamma_{\rm ann}(r_{\rm th})\left(r_{\rm th}/r_\chi\right)^3$, where $r_\chi$ is the blob radius and its value at the onset of self-gravitation is $\Gamma_{\rm ann}(r_{\rm th})=\rho_\star\left<\sigma v\right>_{\rm ann}/(3\sqrt{2\pi}m_\chi)$. Annihilation begins to deplete the blob appreciably when $\Gamma_{\rm ann}\sim t_{\rm drag}^{-1}$, which happens at the radius
\begin{align}
     r_{\rm ann}\sim\left(\frac{\left<\sigma v\right>_{\rm ann}}{c_{\rm drag}(v_{\rm ann})\sigma_{\chi n}v_{\rm ann}}\right)^{1/3}r_{\rm th}\,.
\end{align}
Here  $v_{\rm ann}=\sqrt{3T_{\rm ann}/m_\chi}$ and virial equilibrium gives $T_{\rm ann}\sim T_{\star}r_{\rm th}/r_{\rm ann}$. Since the typical DM velocity at the moment of annihilation, $v_{\rm ann}$, depends on $r_{\rm ann}$, these relations must in general be solved self-consistently for $r_{\rm ann}$.

The subsequent evolution is governed by the competition between drag-driven contraction and annihilation-driven mass loss. Initially, drag removes mechanical energy from the self-gravitating blob, causing it to contract and heat up (due to its negative heat capacity). The increasing density raises the annihilation luminosity at first, but once annihilation becomes efficient, at $r_\chi\sim r_{\rm ann}$, it begins depleting the DM blob, reversing the rise in luminosity. The annihilation rate per particle then evolves toward an attractor where $\Gamma_{\rm ann}=\mathcal{O}(1)t_{\rm drag}^{-1}$ as the blob continues to lose mass, which weakens the gravitational binding and so decreases the blob temperature.\footnote{$s$-wave annihilation removes particles without preference for slow or fast ones. So it does not directly change the velocity distribution of the survivors. The same analysis can be repeated for velocity-dependent annihilation, $\left<\sigma v\right>_{\rm ann}\propto v^{2\ell}$, which preferentially removes fast particles and effectively cools the survivors.} This results in a burst that releases most of the accumulated DM blob's rest mass energy over a few drag times evaluated at $r_{\rm ann}$, $t_{\rm drag}(r_{\rm ann})$. The burst is explosive in the sense that the energy accumulated over $t_{\rm sg}$, which can be millions to billions of years, is released over $t_{\rm drag}\ll t_{\rm sg}$, potentially as short as seconds. The burst ends when the blob's temperature returns back to that of the host star $T_{\star}$. After the burst, the loss of gravitational binding causes the surviving remnant to expand and cool as it re-establishes virial equilibrium. The coupled evolution of the blob's mass, temperature, and annihilation luminosity is derived and solved in Appendix~\ref{a:lightcurve}.

The collapsing blob annihilates rather than forming a BH if $r_{\rm ann}$ is greater than its Schwarzschild radius, $r_{\rm ann}\gg 2GM_\chi^{\rm sg}$, which translates to\footnote{This is a parametric estimate: the exact numerical coefficient depends on the blob profile and the details of the collapse dynamics.}
\begin{align}
    \left<\sigma v\right>_{\rm ann}\gg \left<\sigma v\right>_{\rm ann}^{\rm BH}\sim \mathcal{O}(100)\left(\frac{T_\star}{m_\chi}\right)^3\sigma_{\chi n}\quad \text{(no BH)}\,,\label{eq:BH}
\end{align}
where we used $v\sim 1$ and $c_{\rm drag}\sim 1$ at the threshold of BH formation. 

Quantum degeneracy can become important before the blob reaches its Schwarzschild radius. The classical description fails when the phase-space occupation becomes $\mathcal{O}(1)$, $\rho_\chi/m_\chi\gtrsim p_\chi^3\sim (m_\chi T_\chi)^{3/2}$. For fermionic DM, Fermi pressure may halt the contraction. For bosonic DM, a condensate may form, changing the subsequent evolution without necessarily stopping the collapse. We leave these regimes for future work and restrict our analysis to bursts that occur before the blob becomes degenerate. This imposes an additional lower bound on the annihilation cross-section $\left<\sigma v\right>_{\rm ann}\gtrsim \left<\sigma v\right>_{\rm ann}^{\rm deg}$.

The products of DM annihilation must escape the star to yield an observable signal. Even neutrinos scatter significantly in a WD(NS) if their energies exceed $\sim 100(1)\MeV$. The viable DM for our mechanism is much heavier than these scales. We therefore assume that the DM annihilates into a pair of feebly interacting mediators $\phi$ with mass $m_\phi\ll m_\chi$, which in turn decay to pairs of photons or neutrinos,
\begin{align}
    \chi\bar{\chi}\rightarrow\phi\phi,\quad \phi\rightarrow\gamma\gamma\text{ or }\nu\bar{\nu}\,.
\end{align}
Each mediator carries energy $m_\chi$ and Lorentz factor $\gamma_\phi=m_\chi/m_\phi$. The star is transparent to $\phi$ if $(\rho_*/m_T)\sigma_{\phi T}R_\star\ll 1$, \textit{i.e.}, $\sigma_{\phi T}\lesssim 6\times 10^{-40}(2\times 10^{-45})\text{ cm}^2$ for the WD(NS), where $\sigma_{\phi T}$ is the mediator's scattering cross section with the stellar matter. An observable signal also requires that a sufficient fraction of the mediators decay into SM particles outside the star and before reaching Earth, $R_\star\ll \gamma_\phi\tau_\phi\ll d_\star$. A fraction $r/(\gamma_\phi\tau_{\phi})$ of the burst energy is deposited as heat within a radius $r\ll \gamma_\phi\tau_\phi$ of the star center. A long decay length, $\gamma_\phi\tau_\phi\gg R_\star$, suppresses this heating.

\begin{figure}[t!]
    \centering
    \includegraphics[width=\linewidth]{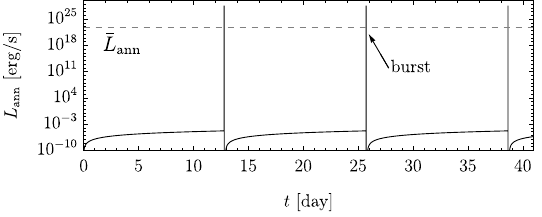}\\
    \includegraphics[width=\linewidth]{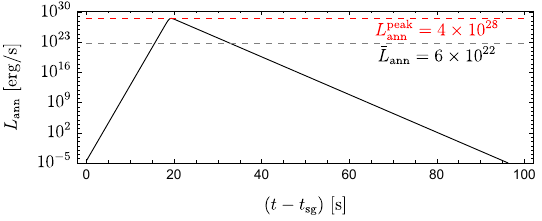}
    \caption{Annihilation luminosity of captured dark matter, Eq.~\eqref{eq:Lann}, in a benchmark neutron star with core temperature $T_\star=1\keV$ for dark matter mass $m_\chi=10^{12}\GeV$, scattering cross section $\sigma_{\chi n}=10^{-37}\text{ cm}^2$, and annihilation cross section $\left<\sigma v\right>_{\rm ann}=10^{-60}\text{ cm}^3\text{s}^{-1}$. \textit{Top:} the luminosity over several cycles. The accumulated dark matter becomes self-gravitating after $t_{\rm sg}\approx 13\text{ days}$, collapses rapidly, and annihilates in a burst. The star survives, accumulation resumes, and the bursts recur every $t_{\rm sg}$. The dashed line marks the time-averaged luminosity $\bar{L}_{\rm ann}= 6\times 10^{22}\text{ erg/s}$, which is the same as the DM capture rate, as in capture-annihilation equilibrium. \textit{Bottom:} zoom on a single burst, with time measured from the onset of self-gravitating collapse. The burst luminosity rises exponentially with $e$-folding time of $\sim 0.3\text{ s}$, peaks at $L_{\rm ann}^{\rm peak}= 4\times 10^{28}\text{ erg/s}\gg \bar{L}_{\rm ann}$, and then decays exponentially more slowly with $e$-folding time of $\sim 1\text{ s}$, giving a distinctive asymmetric light curve.}
    \label{fig:light_curve}
\end{figure}

\subsection{Recurrence}
\label{ss:recurrence}

Consider a cycle that starts with negligible DM in a stellar core at $t=0$. To illustrate the annihilation light curve we assume a regime where $t_{\rm drag}$ is constant. The annihilation luminosity is then (see Appendix.~\ref{a:lightcurve})
\begin{align}
    L_{\rm ann}(t)=\begin{cases}
       \displaystyle M_\chi^{\rm sg}\Gamma_{\rm ann}(r_{\rm th})\left(\frac{t}{t_{\rm sg}}\right)^2, &t\leq t_{\rm sg}\\
       \displaystyle \frac{3M_\chi^{\rm sg}}{2t_{\rm drag}} \frac{e^{x}}{(1+e^x)^{5/4}}, &t\geq t_{\rm sg}
    \end{cases}\,.\label{eq:Lann}
\end{align}
where $\Gamma_{\rm ann}(r_{\rm th})\sim \rho_\star\left<\sigma v\right>_{\rm ann}/2m_\chi$, $x\equiv (t-t_{\rm half})/(t_{\rm drag}/6)$ and $t_{\rm half}=t_{\rm sg}+(t_{\rm drag}/6)\ln[3/(2\Gamma_{\rm ann}(r_{\rm th})t_{\rm drag})]$ is the time when the annihilation rate reaches half its asymptotic value. The first line describes annihilation in the growing thermal DM blob, and the second describes the collapse and depletion after self-gravitation. Almost all of $M_{\chi}^{\rm sg}$ is released after $t_{\rm sg}$. The phase before $t_{\rm sg}$ releases only a fraction, $\Gamma_{\rm ann}(r_{\rm th})t_{\rm sg}\ll 1$, of $M_\chi^{\rm sg}$. The burst luminosity peaks at $\approx 0.8M_\chi^{\rm sg}/t_{\rm drag}$ and has a full width at half maximum of $\sim t_{\rm drag}$. The light curve is asymmetric: it rises with $e$-folding time $t_{\rm drag}/6$ and decays with $2t_{\rm drag}/3$; see Fig.~\ref{fig:light_curve}. If $v_{\chi}$ exceeds $v_T$ before annihilation sets in, the rise is similar but the late decay follows a power law, $L_{\rm ann}\propto t^{-7/2}$.

After the burst, the small remnant expands and relaxes toward the thermal profile. Capture continues replenishing the DM population and initiating the next cycle. Averaged over many cycles, the annihilation luminosity equals the DM mass capture rate, $\overline{L}_{\rm ann}\approx M_\chi^{\rm sg}/t_{\rm sg}\approx \dot{M}_\chi^{\rm cap}= m_\chi \Gamma_{\rm cap}$, as in capture-annihilation equilibrium. However, explosive annihilation concentrates the emission into bursts with $t_{\rm drag}\ll t_{\rm sg}$ and peak luminosities $L_{\rm ann}^{\rm peak}\sim\dot{M}_\chi^{\rm cap}t_{\rm sg}/t_{\rm drag}\gg \bar{L}_{\rm ann}$. For the example of Fig.~\ref{fig:light_curve} the enhancement is $L_{\rm ann}^{\rm peak}/\bar{L}_{\rm ann}\approx6\times10^5$.

\begin{figure*}[t!]
    \centering
    \includegraphics[width=0.495\linewidth]{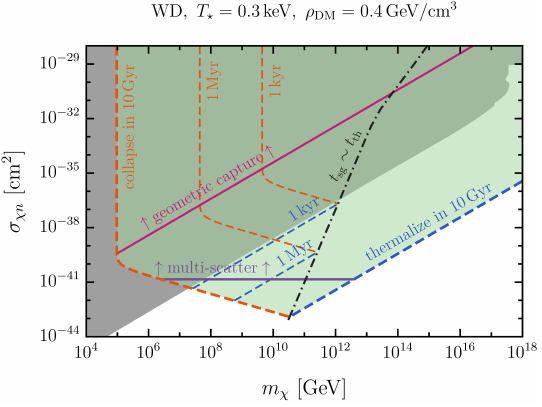}
    \includegraphics[width=0.495\linewidth]{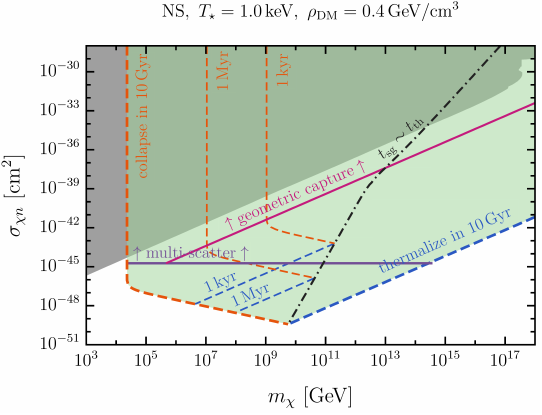}
    \caption{Parameter space for self-gravitating collapse in a white dwarf with core temperature $T_\star=0.3\keV$ (\textit{left}) and in a neutron star with $T_\star=1\keV$ (\textit{right}); the benchmark properties of these stars are given in the second paragraph of Sec.~\ref{sss:capture}. Here we take the dark matter density and velocity dispersion in the solar neighborhood, $\rho_{\rm DM}=0.4\GeV/\text{cm}^3$ and $\sigma_v=10^{-3}$. The parameter space for compact objects in the Galactic Center, for instance, is different. Inside the green region, captured dark matter undergoes self-gravitating collapse within 10 Gyr. Its orange-dashed left boundary is where the accumulation time to become self-gravitating is $t_{\rm sg}=10\text{ Gyr}$; the orange-dashed lines inside mark $t_{\rm sg}=1\text{ kyr}$ and 1 Myr. Its blue-dashed right boundary is where thermalization takes $t_{\rm th}=10\text{ Gyr}$; the blue-dashed lines inside mark $t_{\rm th}=1\text{ kyr}$ and 1 Myr. The black dot-dashed line is where $t_{\rm sg}\sim t_{\rm th}$. Above the light-purple line, a dark matter particle scatters more than once in a single crossing through the star. Above the magenta line, the dark matter capture is geometric. The gray region combines limits from previous searches. Its visible  boundary is set by constraints from LZ single-scatter and multi-scatter limits (extrapolated down to $10^4\GeV$) \cite{LZ:2024psa}, XENON1T multi-scatter \cite{XENON:2023iku}, DEAP-3600 \cite{DEAPCollaboration:2021raj}, and DAMA \cite{Bernabei:1999ui}. Other overlapping limits come from interstellar gas clouds \cite{Bhoonah:2020dzs}, CRESST and CDMS-I \cite{Kavanagh:2017cru}, CDMS and EDELWEISS \cite{Albuquerque:2003ei,PhysRevLett.91.229903}, a detector at the University of Chicago \cite{Cappiello:2020lbk}, the Skylab and Ohya etch detector\cite{Bhoonah:2020fys}, ancient mica \cite{Acevedo:2021tbl}, the MAJORANA demonstrator \cite{Clark:2020mna}, IceCube with 22 strings \cite{Albuquerque:2010bt}, XQC \cite{Erickcek:2007jv}, and CMB measurements \cite{Gluscevic:2017ywp}; see \cite{Carney:2022gse} for the individual limits.}
    \label{fig:WD_sigma_chi_T}
\end{figure*}
\subsection{Parameter Space}

\label{ss:parameterspace}

The explosive annihilation mechanism is controlled primarily by the DM mass $m_\chi$, the DM-nucleon scattering cross section $\sigma_{\chi n}$, and the DM annihilation cross section $\left<\sigma v\right>_{\rm ann}$, together with the stellar properties and the local DM environment. These parameters play distinct roles: $\sigma_{\chi n}$ controls capture and energy loss through drag, while $\left<\sigma v\right>_{\rm ann}$ determines whether the accumulated population reaches self-gravitation and how far it collapses before depletion.

When annihilation during accumulation is negligible, capture, thermalization, and the self-gravitation threshold are independent of $\left<\sigma v\right>_{\rm ann}$. The resulting $\sigma_{\chi n}$ vs $m_\chi$ parameter space is shown in Fig.~\ref{fig:WD_sigma_chi_T}. This part of the evolution fixes the total burst energy $E_{\rm burst}=M_\chi^{\rm sg}$ and the recurrence time $t_{\rm sg}$. The upper, left, and right boundaries of the viable parameter space are set, respectively, by direct-detection constraints (mainly from LZ), by the requirement that self-gravitation is reached within the stellar lifetime $t_{\rm sg}\lesssim t_\star$ (since $t_{\rm sg}\propto m_\chi^{-3/2}$ for geometric capture and $\propto \sigma_{\chi n}^{-1}m_\chi^{-1/2}$ for subgeometric capture), and by the requirement that thermalization occurs fast enough that $t_{\rm th}\lesssim t_\star$ (since $t_{\rm th}\propto \sigma_{\chi n}^{-3/2}m_\chi^{3/2}$). Our treatment further assumes $t_{\rm th}\lesssim t_{\rm sg}$ to make the analysis tractable.

\begin{figure*}[t!]
    \centering
    \includegraphics[width=0.495\linewidth]{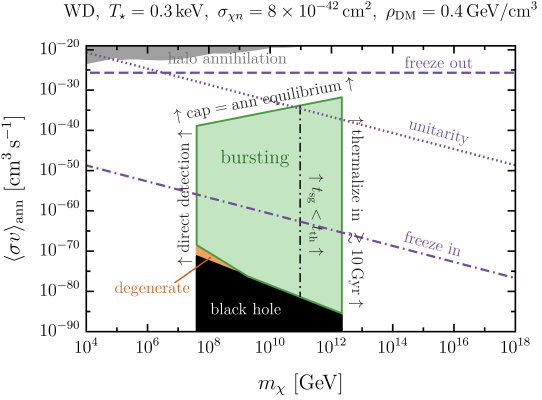}
    \includegraphics[width=0.495\linewidth]{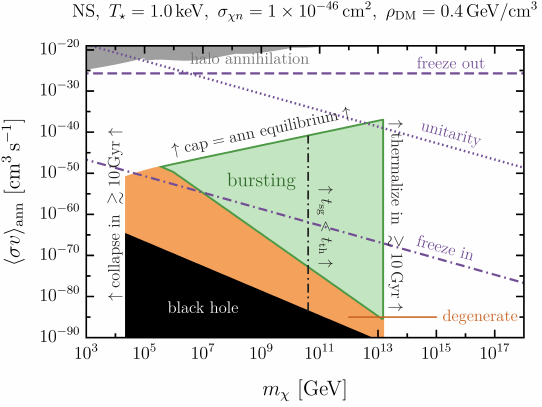}
\caption{Bursting window for a white dwarf with core temperature $T_\star=0.3\keV$ at scattering cross section $\sigma_{\chi n}=8\times 10^{-42}\text{ cm}^2$ (\textit{left}), and for a neutron star with $T_\star=1\keV$ and $\sigma_{\chi n}=1\times 10^{-46}\text{ cm}^2$ (\textit{right}); the benchmark properties of these stars are given in the second paragraph of Sec.~\ref{sss:capture}. Here we take the dark matter density and velocity dispersion in the solar neighborhood, $\rho_{\rm DM}=0.4\GeV/\text{cm}^3$ and $\sigma_v=10^{-3}$. The parameter space for compact objects in the Galactic Center, for instance, is different. The bursting window is shown in green where the collapsing blob remains non-degenerate and orange where it becomes degenerate. Above the window, capture and annihilation reach equilibrium before the blob becomes self-gravitating. Below it, the collapsing blob forms a black hole (black). The gray region is excluded by the combined indirect-detection limits on dark matter annihilation in Galaxy and in dwarf galaxies, for the $b\bar b$ channel \cite{Hu:2023iex,Dubey:2026jfa}. Different background models and annihilation channels yield a few orders of magnitudes difference in the limit on the annihilation cross section \cite{Boehm:2025qro}. The black dot-dashed line is where $t_{\rm sg}\sim t_{\rm th}$. The purple lines show the freeze-out and freeze-in cross sections and the unitarity bound.}
    \label{fig:WD_sigma_ann}
\end{figure*}

The annihilation cross section decides the outcome during the self-gravitating blob collapse. A slice of the $\left<\sigma v\right>_{\rm ann}$ vs $m_\chi$ parameter space for a fixed $\sigma_{\chi n}$ is displayed in Fig.~\ref{fig:WD_sigma_ann}. For $\left<\sigma v\right>_{\rm ann}\gtrsim \left<\sigma v\right>_{\rm ann}^{\rm cap=ann}$, with $\left<\sigma v\right>_{\rm ann}^{\rm cap=ann}\propto m_\chi^{5/2}(m_\chi^{3/2})$ for geometric(sub-geometric) capture, capture and annihilation reach  equilibrium and the DM annihilates steadily. At very small annihilation cross sections, $\left<\sigma v\right>_{\rm ann}\lesssim \left<\sigma v\right>_{\rm ann}^{\rm BH}\propto \sigma_{\chi n} m_\chi^{-3}$, the blob reaches its Schwarzschild radius before annihilation becomes important. In between, there is a window spanning several tens of orders of magnitude in $\left<\sigma v\right>_{\rm ann}$, in which the collapsing blob annihilates in a burst. The regime in which our analysis applies is further restricted by avoiding degeneracy ($\left<\sigma v\right>_{\rm ann}\gtrsim \left<\sigma v\right>_{\rm ann}^{\rm deg}$). For a fixed $\sigma_{\chi n}$, the lower and upper ends of the $m_\chi$ range are set by $t_{\rm sg}\lesssim t_{\star}$ and $t_{\rm th}\lesssim t_{\star}$, respectively, as described in the previous paragraph.

The small annihilation cross sections required for bursting are compatible with the partial-wave unitarity bound $\left<\sigma v\right>_{\rm ann}\leq 4\pi/(m_\chi^2 v)=2\times 10^{-28}\text{ cm}^3/\text{s}(m_\chi/\PeV)^{-2}v^{-1}$, which is particularly restrictive for heavy DM \cite{Griest:1989wd,Carney:2022gse}, and typically lie far below the thermal freeze-out line, $\left<\sigma v\right>_{\rm ann}^{\rm (FO)}=2\times 10^{-26}\text{ cm}^3\text{s}^{-1}$. Both the unitarity bound and the freeze-out line lie many orders of magnitude below existing indirect-detection bounds on halo annihilation at these masses \cite{Carney:2022gse}. As we will show in later sections, compact objects can probe this observationally challenging regime.

Such small annihilation cross sections motivate production mechanisms other than standard thermal freeze-out. In much of the bursting parameter space, the DM was never in a thermal equilibrium with the primordial plasma in standard cosmology with reheating temperature $T_{\rm reh}\gg m_\chi$. The ratio of the production rate to the Hubble rate peaks around $T\sim m_\chi$, so thermalization requires $\left<\sigma v\right>_{\rm ann}\gtrsim \left<\sigma v\right>_{\rm ann}^{\rm (th)}\sim (H/0.2T^3)_{T\sim m_\chi}\sim 9\times 10^{-41}\text{ cm}^3\text{s}^{-1}\left(m_\chi/\PeV\right)^{-1}$. Below this value, an abundance of $\chi$ arises via freeze-in \cite{Hall:2009bx,Bernal:2017kxu, Bernal:2026clv}. The yield can be estimated as $Y_\chi\sim (4\times 10^{-4}T^3\left<\sigma v\right>_{\rm ann} H^{-1})_{T\sim m_\chi}$. These assume the annihilation cross section reduces as $T^{-2}$ at $T\gtrsim m_\chi$ so that the production peaks near $T\sim m_\chi$. Hitting the observed DM abundance, $Y_\chi=4\times 10^{-10}(m_\chi/\GeV)^{-1}$, requires $\left<\sigma v\right>_{\rm ann}^{\rm (FI)}=2\times 10^{-53}\text{ cm}^3\text{s}^{-1}\left(m_\chi/\PeV\right)^{-2}$. The freeze-in line cuts through the middle of both the WD and NS bursting windows. The same interaction can thus set both the cosmological abundance and the burst dynamics, making this scenario a probe of ultraheavy DM production  in the very early universe.

Away from the freeze-in line, the correct  abundance may be produced with $T_{\rm reh}\lesssim m_\chi$, in a non-standard thermal and expansion history, non-thermally via gravitational production during or after inflation, or via other mechanisms \cite{Chung:1998zb,Kolb:2023ydq,Figueroa:2018twl, Figueroa:2019paj,Henrich:2025sli,Henrich:2025gsd}.

In Appendix.~\ref{a:model}, we present an example model in which one mediator is responsible for DM-nucleon scattering while another carries the annihilation energy out of the star. Separating these roles allows efficient capture while having weak annihilation and feebly interacting escaping mediators.

\section{Burst Properties}

\label{s:burstproperties}

We now translate the burst dynamics into observables. A burst is characterized by its total energy $E_{\rm burst}$ (set by the self-gravitation threshold), its duration $\Delta t_{\rm burst}$ (set by the drag rate at the onset of annihilation), its recurrence time $t_{\rm sg}$ (set by the capture rate and the self-gravitation threshold), and its spectrum (set by $m_\chi$ and the annihilation channel). These depend mainly on $m_\chi$, $\sigma_{\chi n}$, $T_\star$, and the DM environment of the star. The annihilation cross section $\left<\sigma v\right>_{\rm ann}$ determines whether the DM in a star bursts or annihilates steadily, and it affects the $\Delta t_{\rm burst}$ for WDs.

We take as a reference the maximum scattering cross section allowed by the current LZ limit, extrapolated linearly in mass, $\sigma_{\chi n}^{\rm LZ}\approx 10^{-43}\text{ cm}^2(m_\chi/\PeV)$. We assume the halo profile \cite{Navarro:1995iw,McMillan:2016jtx}
\begin{align}
    \rho_{\rm DM}(r)=\frac{\rho_0}{\left(r/r_s\right)^{\gamma}\left(1+r/r_s\right)^{3-\gamma}}\,,\label{eq:DMprofile}
\end{align}
with $r_s=12\text{ kpc}$, normalized to $0.4\GeV/\text{cm}^3$ at 8 kpc. We take $\gamma=1$ as default and $\gamma=3/2$ as a steeper alternative.

\subsection{Bursts from a Star}

\label{ss:burstsfromastar}

\textit{Total energy.---}A burst releases approximately the rest-mass energy of the blob at the onset of self-gravitation, $E_{\rm burst}=M_\chi^{\rm sg}$. For our benchmark stars,
\begin{align}
    E_{\rm burst}=\begin{cases}
        \displaystyle 2\times 10^{41}\text{ erg}\left(\frac{T_\star}{0.3\keV}\right)^{3/2}\left(\frac{m_\chi}{\PeV}\right)^{-3/2} \text{(WD)}\\
        \displaystyle 7\times 10^{37}\text{ erg}\left(\frac{T_\star}{\keV}\right)^{3/2}\left(\frac{m_\chi}{\PeV}\right)^{-3/2}\quad \text{(NS)}
    \end{cases}
\end{align}
The total burst energy decreases with $m_\chi$ and depends on neither $\sigma_{\chi n}$ nor $\left<\sigma v\right>_{\rm ann}$, nor the DM density and velocity dispersion around the star.

\textit{Spectrum.---} In the minimal model, each annihilation produces two light mediators, each carrying energy $m_\chi$. The mediator decay produces a box spectrum for the $\gamma$ or $\nu$ products in the limit $m_\chi\gg m_\phi$
\begin{align}
    \frac{dN_{\gamma,\nu}}{dE}=\frac{2M_\chi^{\rm sg}}{m_\chi^2}\Theta(m_\chi-E)\,,
\end{align}
obtained by boosting the monochromatic spectrum from the mediator's rest frame. A burst thus yields $2M_\chi^{\rm sg}/m_\chi$ quanta, with mean energy $m_\chi/2$. The energy per logarithmic energy interval rises as $E^2dN/dE\propto E^2$ and terminates at $E=m_\chi$. Photons with energy $E_\gamma\gtrsim m_e^2/T_{\rm CMB}\sim \PeV$ pair-produce on the CMB with attenuation length $\lesssim 10\text{ kpc}$. Starlight and dust also contribute to the attenuation, particularly near the inner Galaxy. As discussed at the end of this section, this attenuation can be avoided with sufficiently long-lived mediators. For neutrinos produced by light on-shell mediators, the center-of-mass energy of each decay is set by the mediator mass, so electroweak showering is avoided even when the neutrinos exceed PeV energies in the Galactic frame.

\textit{Duration.---}The intrinsic duration of the burst is about one drag time at the onset of annihilation, $t_{\rm drag}^{\rm ann}=m_\chi/(c_{\rm drag}\rho_\star \sigma_{\chi n}v_{\rm ann})$. Mediator decay and propagation add a spread
$\Delta t_{\rm decay}\sim \gamma_\phi\tau_\phi\left(1/v_\phi-1\right)\approx \tau_\phi/2\gamma_\phi$. This is typically small because for a light mediator $\phi$ both $\phi$ and its $\gamma,\nu$ decay products move at nearly the speed of light. We choose mediators for which this spread is subdominant and the burst duration is  $\Delta t_{\rm burst}\sim t_{\rm drag}^{\rm ann}$,
\begin{align}
    \Delta t_{\rm burst}=&\left[\frac{\sigma_{\chi n}}{\sigma_{\chi n}^{\rm LZ}(m_\chi)}\right]^{-1}\nonumber\\
    &\times\begin{cases}
         1\text{ week}\text{ to }7\text{ months}\left(\frac{T_\star}{0.3\,\keV}\right)^{-1/2} \text{(WD)}\\
         2\text{ s}\text{ to }1\text{ min} \quad\quad\quad\quad\quad\quad\quad\quad\,\,\,\,\,\text{ (NS)}
    \end{cases}\,,\label{eq:duration}
\end{align}
where the $T_\star$ dependence applies only to the upper end of the WD range and only while $3T_\star\gtrsim \omega_p\approx 0.6\keV$. Since $\sigma_{\chi n}^{\rm LZ}$ scales linearly with $m_\chi$, the explicit mass dependence of the drag time cancels. The duration depends on the DM velocity when annihilation occurs. The lower end of the WD $\Delta t_{\rm burst}$ range corresponds to the highest relative velocity at which coherent scattering off nuclei applies, $v_{\rm ann}\approx v_{\rm coh}$. The upper end corresponds to $v_{\rm ann}\lesssim v_T$, where $c_{\rm drag}=A^4v_T/v$. Between these extremes, the duration scales as $\propto \left<\sigma v\right>_{\rm ann}^{1/5}$. At still smaller $\left<\sigma v\right>_{\rm ann}$, coherent scattering becomes form factor-suppressed before annihilation occurs and the burst lengthens again. For NSs, the lower and upper end correspond to annihilation setting in at $v\gtrsim v_\Delta$ and $v\lesssim v_\Delta$, respectively. Depending on the experimental exposure $t_{\rm obs}$ relative to $\Delta t_{\rm burst}$, a burst appears as a transient or as an enhanced steady signal.

\textit{Recurrence time.---}The recurrence time is the time required to replenish the self-gravitating mass $t_{\rm sg}=M_\chi^{\rm sg}/\dot{M}_\chi^{\rm cap}$. Near the Sun, with $\rho_{\rm DM}=0.4\GeV/\text{cm}^3$ and $\sigma_v\sim 10^{-3}$, and for $\sigma_{\chi n}=\sigma_{\chi n}^{\rm LZ}$, the benchmark NS captures geometrically with $\dot{M}_\chi^{\rm cap}\sim 30\text{ g/s}$. The benchmark WD captures only a fraction $2\times 10^{-5}$ of the incoming particles, giving a rate $\dot{M}_\chi^{\rm cap}\sim 0.2\text{ g/s}$. The corresponding recurrence times are\footnote{Main-sequence stars do not produce annihilation bursts. At $\sigma_{\chi n}=\sigma_{\chi n}^{\rm LZ}$ and $m_\chi=1\PeV$, reaching self-gravitation takes $t_{\rm sg}\sim 10^{12}\text{ Gyr}$. This is why we consider compact objects.}
\begin{align}
    &t_{\rm sg}= \left(\frac{\rho_{\rm DM}}{0.4\GeV/\text{cm}^3}\right)^{-1}\left(\frac{m_\chi}{\PeV}\right)^{-3/2}\nonumber\\
    &\times\begin{cases}
         3\times 10^{13}\text{ yr}\left(\frac{T_\star}{0.3\keV}\right)^{3/2}\left(\frac{\sigma_v}{10^{-3}}\right)^3 \left(\frac{\sigma_{\chi n}}{\sigma_{\chi n}^{\rm LZ}}\right)^{-1} \text{(WD)}\\
         7\times 10^{7}\text{ yr}\left(\frac{T_\star}{\keV}\right)^{3/2}\left(\frac{\sigma_v}{10^{-3}}\right)\quad\quad\quad\quad\quad\quad\text{(NS)}      
    \end{cases}\,.
\end{align}
The factor $(\sigma_{\chi n}/\sigma_{\chi n}^{\rm LZ})^{-1}$ applies only to WDs since NS capture is geometric. Experimental exposures are typically around  $t_{\rm obs}=1\text{-}10\text{ yr}$. Since $t_{\rm sg}\gg 1\text{ yr}$, the recurrence of an individual source is likely not observable in practice.

\textit{Model handles.---}
Certain model-building choices can make the bursts more detectable. 

\textit{(i) Long-lived mediator. }A sufficiently long-lived mediator can transport the burst energy over Galactic distances before decaying, reducing photon attenuation, at the cost of an additional time spread $(\gamma_\phi\tau_\phi)/(2\gamma_\phi^2)$. For $\gamma_\phi \tau_\phi\sim 10\text{ kpc}$, a boost of order $\gamma_\phi=m_\chi/m_\phi\sim 10^4$ keeps this spread about an hour. Decay lengths $\gamma_\phi\tau_\phi\gg \text{AU}$ also suppress the signal from DM captured by the Sun, weakening solar gamma-ray constraints on long-lived mediators \cite{Batell:2009zp, Leane:2017vag}.

\textit{(ii) Cascade decays.} Cascade decays through a chain of $n$ additional dark states can increase the photon multiplicity and shift the spectrum to lower energies \cite{Elor:2015bho}. If each binary cascade step doubles the number of final photons, one annihilation produces approximately $2^{n+2}$ photons with energies $\sim m_\chi/2^{n+1}$, where $n=0$ corresponds to direct decay of the two primary mediators into photon pairs. Such cascades can improve photon statistics and can move the signal into a detector's most sensitive energy range. 

\textit{(iii) Subdominant DM component. } The $\chi$ may constitute only a fraction $f_\chi\ll 1$ of the DM density. Direct-detection limits on the scattering cross section then relax as $\sigma_{\chi n}^{\rm LZ}\propto f_\chi^{-1}$. Saturating the relaxed limit shortens the drag time as $t_{\rm drag}^{\rm min}\propto (\sigma_{\chi n}^{\rm LZ})^{-1} \propto f_\chi$, without changing the total burst energy $M_\chi^{\rm sg}$. While the NS geometric capture rate decreases as $\propto f_\chi$, the sub-geometric WD capture rate $\Gamma_{\rm cap}\propto f_\chi\sigma_{\chi n}$ is unchanged at the relaxed cross-section limit. This makes individual WD bursts more explosive: the ratio $t_{\rm sg}/t_{\rm drag}$ grows as $f_\chi^{-1}$ or as $f_\chi^{-2}$ once capture becomes geometric. A subdominant component can therefore produce shorter, brighter bursts than the dominant DM.

\subsection{Bursting Population}
\label{ss:burstingpopulation}

Stars accumulate DM faster in regions of high DM density and low velocity dispersion. In the capture regimes relevant to our benchmarks, $t_{\rm sg}$ scales as $\sigma_v^3/\rho_{\rm DM}$ (WD) or $\sigma_v/\rho_{\rm DM}$ (NS).\footnote{WD capture is dominated by the slowest DM particles, so it scales as $\dot{M}_\chi^{\rm cap}\propto \rho_\chi \sigma_v^{-3}$, more sensitive to the velocity dispersion $\sigma_v$ than geometric capture, $\propto\rho_\chi\sigma_v^{-1}$.} A star can produce a burst only if $t_{\rm sg}\lesssim 10\text{ Gyr}$. The benchmark NS satisfies this condition essentially throughout the Galaxy. The benchmark WD does not satisfy it near the Sun. It bursts only where 
\begin{align}
    \rho_{\rm DM}\gtrsim &\text{max}\left[\rho_{\rm DM}^{\text{(sg)}},\rho_{\rm DM}^{\rm (cap=ann)}\right]\,,\\
    \rho_{\rm DM}^{\text{(sg)}}\sim&10^3\GeV\text{cm}^{-3}\left(\frac{\sigma_{\chi n}}{\sigma_{\chi n}^{\rm LZ}}\right)^{-1}\left(\frac{m_\chi}{\PeV}\right)^{-3/2}\nonumber\\
    &\times\left(\frac{T_\star}{0.3\keV}\right)^{\frac{3}{2}}\left(\frac{\sigma_v}{10^{-3}}\right)^{3}\,,\\
    \frac{\rho_{\rm DM}^{\rm (cap=ann)}}{\rho_{\rm DM}^{\text{(sg)}}}\sim &7\times 10^{-6}\left(\frac{\left<\sigma v\right>_{\rm ann}}{10^{-46}\text{ cm}^3/\text{s}}\right)\left(\frac{m_\chi}{\PeV}\right)^{-1}\nonumber\\
    &\times\left(\frac{\rho_\star}{3\times 10^6\text{ g/cm}^3}\right)\,.
\end{align}
The first threshold ensures $t_{\rm sg}\lesssim 10\text{ Gyr}$ and the second one, $\rho_{\rm DM}^{\rm (cap=ann)}=\rho_{\rm DM}^{\rm (sg)}[\rho_\star\left<\sigma v\right>_{\rm ann}t_\star/(3\sqrt{2\pi}m_\chi)]$, ensures self gravitation is reached before capture-annihilation equilibrium. The $\sigma_v^3$ scaling holds until WD capture becomes geometric, at $\sigma_v\approx 4\times 10^{-6}(\sigma_{\chi n}/\sigma_{\chi n}^{\rm LZ})^{1/2}$. Below that, the required density scales as $\sigma_v$.  The inner halo densities are $\rho_{\rm DM}=9\times10^{3}\GeV/\text{cm}^3(r/\text{pc})^{-1}$ for $\gamma=1$ and $\rho_{\rm DM}=6\times10^{5}\GeV/\text{cm}^3(r/\text{pc})^{-3/2}$ for $\gamma=3/2$. At $m_\chi=1\PeV$, the benchmark WD therefore reaches self-gravitation within 10 Gyr only within $r\lesssim 7(60)\text{ pc}$ of Sgr A$^*$ for $\gamma=1(3/2)$. This radius grows as $m_\chi^{3/(2\gamma)}$. \footnote{WDs in ultrafaint dwarfs gain both from stronger gravitational focusing and from a larger capture fraction, because the arriving DM particles are slower and hence easier to stop. In Segue I, with $\rho_{\rm DM}\sim 70\GeV/\text{cm}^3$ and $\sigma_v\sim 1\times 10^{-5}$, the benchmark WD at $m_\chi=1\PeV$ exceeds the DM density threshold by $\sim 10^5$ and bursts every $t_{\rm sg}\sim 10^5\text{ yr}$ \cite{Simon:2010ek}. With only $\mathcal{O}(100)$ WDs in Segue I at a distance of $\sim 20\text{ kpc}$, the collective bursts are rarer and individually weaker than Galactic Center bursts.}

\textit{Stellar population model.---} We model the nuclear star cluster, the nuclear stellar disk, and the bulge by a single spherical stellar mass density \cite{Launhardt:2002tx}
\begin{align}
    \rho_{\rm star}(r)&\sim 2\times10^{5}M_\odot\text{pc}^{-3}\left(\frac{r}{\text{pc}}\right)^{-1.8}, &r\lesssim\text{kpc}\,.
\end{align}
This reproduces the nuclear star cluster mass, $M_\star(<10\text{ pc})=3\times 10^7M_\odot$, and the nuclear stellar disk mass, $M_\star(<200\text{ pc})=10^9M_\odot$. The Galactic disk is negligible for the signals considered here, because the signals are dominated by the inner $\sim 100\text{ pc}$, where $\rho_{\rm DM}$ is highest. We take
$n_{\rm WD}=0.1 \rho_{\rm star}/M_\odot$ and $n_{\rm NS}=0.01 \rho_{\rm star}/M_\odot$, which yields $\sim 3\times 10^6$ WDs and $\sim 3\times 10^5$ NSs within 10 pc of Sgr A$^*$. For simplicity, we keep $\sigma_v=10^{-3}$. This is within $\sim 25\%$ of the dispersion obtained from the Jeans equation at $r=1\text{-}300\text{ pc}$, where the signal dominates. The population burst rate from $r_{\rm min}<r<r_{\rm max}$ around Sgr A$^*$ is
\begin{align}
    \Gamma_{\rm burst}=\int_{r_{\rm min}}^{r_{\rm max}} dr\,4\pi r^{2}\frac{n_{\rm WD/NS}(r)}{t_{\rm sg}(r)}\Theta[t_\star-t_{\rm sg}(r)]\,.
\end{align}
The step function removes stars that do not accumulate to $M_\chi^{\rm sg}$ within $t_\star=10\text{ Gyr}$. It is irrelevant for NSs because they have $t_{\rm sg}\ll t_\star$ throughout the Galaxy, and for WDs it cuts the radial integral off at the radius where $t_{\rm sg}(r)=t_\star=10\text{ Gyr}$. For $\gamma=1\,(3/2)$, $r_{\rm min}=0.1\text{ pc}$, and $r_{\rm max}=10\text{ pc}$, we find $0.3(20)\text{ bursts}/\text{decade}$ for WDs at $m_\chi=10\PeV$, and $400(3\times 10^4)\text{ bursts}/\text{decade}$ for NS at $m_\chi=1\PeV$. These bursts are distributed as $d\Gamma_{\rm burst}/d\ln r\propto r^3\rho_{\rm star}\rho_{\rm DM}\propto r^{1.2-\gamma}$, so the contribution per logarithmic radius is nearly flat, rising slowly for $\gamma=1$ and falling slowly for $\gamma=3/2$.

\subsection{Effects of Crystallization and Nucleon Pairing}

\label{ss:crystalandpairing}
Our main analysis assumes a liquid WD core and an NS core with paired neutrons but unpaired protons. Here we discuss how the bursts change if the WD core is crystallized or if all nucleons at the NS center are paired. DM capture is insensitive to either because it involves momentum transfers far above the lattice scale of a WD crystal and energy transfers far above any pairing gap in an NS. Only the late stages of thermalization, when the DM moves slowly, may be affected. Changes to the drag would then alter the thermalization time and the burst duration, and, if thermalization stalls above $T_\star$, also the burst energy.

A C/O WD core at $\rho_\star=3\times 10^6\text{ g/cm}^3$ may crystallize below $T_\star\sim 0.3\keV$, close to our benchmark temperature. In a crystal the ions are localized by harmonic potentials, and their motion includes zero-point oscillations at the ion plasma frequency, $\omega_p\sim 0.6\keV$, with typical speed $v\sim \sqrt{\omega_p/m_T}$.  At sufficiently high momentum transfers, scatterings with DM are impulsive and occur as if the ions are free particles with speed $v_T\sim \sqrt{\text{max}(3T_\star,\omega_p)/m_T}\sim 2\times 10^{-4}$ \cite{Bell:2024qmj}. For our benchmark WD, $3T_\star>\omega_p$ so this reduces to the ion speed assumed in our main analysis. Late in thermalization, the DM particles move slowly, and can exchange only a small energy per collision. However, the momentum transfer is still set by the motion of the ions, $q\sim m_Tv_T\sim 5\MeV$. The drag is then determined by the crystal's response at these momenta and is $\mathcal{O}(1)$ consistent with the drag obtained in the impulse approximation. Our results therefore carry over unchanged to crystallized WD cores.

If all nucleons at the NS center are paired, the drag shuts off for DM slower than the pair-breaking speed, $v_\Delta=\Delta/p_F$, and thermalization through nucleon scattering essentially stops at $v\sim v_\Delta$. This stalling can be accounted for by the replacement $T_\star\rightarrow \text{max}(T_\star,T_\Delta)$, where $T_\Delta=m_\chi v_\Delta^2/2\sim 20\MeV (m_\chi/\PeV)(\Delta/0.1\MeV)^2$. The DM particles then settle on orbits with virial velocities $v\sim v_\Delta$, forming a blob of radius $r_\chi\sim v_\Delta\sqrt{3/(4\pi G\rho_\star)}\sim 4\text{ m}$. This implies a self-gravitating mass of $M_\chi^{\rm sg}\sim 2\times 10^{44}\text{ erg}$ which sets the burst energy, independent of $m_\chi$ and $T_\star$. The recurrence time $t_{\rm sg}\equiv (M_\chi^{\rm sg}/m_\chi)/\Gamma_{\rm cap}$ increases correspondingly. The gap does not prevent collapse of the self-gravitating blob. As the blob contracts, its gravitational potential deepens, increasing the DM speed above $v_\Delta$. This resumes drag, which makes the blob contract and speed up further, so the drag stays on, and the collapse proceeds on the neutron drag time, $t_{\rm drag}\sim 2\text{ s}$ at $\sigma_{\chi n}=\sigma_{\chi n}^{\rm LZ}$. A single NS burst at the Galactic Center then delivers $4\times 10^5\text{ photon/km}^2(m_\chi/\PeV)^{-1}$ within 2 s, so individual NS bursts become detectable.

\section{Detection Prospects}
\label{s:detectionprospects}

Whether the DM bursts or stays in capture-annihilation equilibrium, each star's time-averaged luminosity equals its DM mass capture rate, $\dot{M}_\chi^{\rm cap}$.  The  expected number of photons or neutrinos recorded during an exposure $t_{\rm obs}$ from within $0.7^\circ$ ($r\lesssim 100\text{ pc}$) of Sgr A$^{\star}$, where most of the signal originates, is
\begin{align}
    N_{\rm event}^{\rm (GC)}\sim &\frac{2\Gamma_{\rm burst}M_\chi^{\rm sg}/m_\chi}{4\pi d_{\rm GC}^2}A_{\rm eff}t_{\rm obs}\nonumber\\
    \sim &\left(\frac{A_{\rm eff}}{\text{km}^2}\right)\left(\frac{t_{\rm obs}}{10\text{ yr}}\right) \left(\frac{m_\chi}{\PeV}\right)^{-1}\nonumber\\
    &\times\begin{cases}
        2\,(200) &\text{(WD)}\\
        80(3700) &\text{(NS)}
    \end{cases}\,.\label{eq:NeventGC}
\end{align}
for $\gamma=1\,(3/2)$, $d_{\rm GC}=8\text{ kpc}$, and $\sigma_{\chi n}=\sigma_{\chi n}^{\rm LZ}$. The $m_\chi^{-1}$ scaling is exact for NSs. For WDs the numbers are for $m_\chi=1\PeV$, where only stars at $r\lesssim r_{\rm cut}=7(60)\text{ pc}$ contribute. At higher masses this radius grows and $N_{\rm event}^{\rm GC}\propto m_\chi^{-1}r_{\rm cut}^{1.2-\gamma}$. Eq.~\eqref{eq:NeventGC} is the average over many realizations. When the number of bursts expected within the experimental exposure is small, $\Gamma_{\rm burst}t_{\rm obs}\lesssim 1$, the signal fluctuates strongly.

Burstiness of the signal does not change the expected total number of recorded events, only how they are distributed in time. The difference between diffuse and single-burst searches lies in the background each search competes with. A diffuse signal competes with all the background within the point-spread function over $t_{\rm obs}$, whereas a burst competes only with the background accumulated during $\Delta t_{\rm burst}$.

The critical mass for self-gravitation scales as $M_\chi^{\rm sg}\propto \rho_\star r_{\rm th}^3\propto \rho_\star^{-1/2}$. Due to its high $\rho_\star$, NSs produce frequent, weak bursts, whose aggregate appears as a diffuse signal. For NSs, a diffuse search is the only option, since each burst delivers far less than one event. WDs produce rare, energetic bursts that can be individually resolved. A burst search is advantageous whenever the background is significant, as for WD bursts at $\sim 1-100\TeV$ toward the Galactic Center. There the steady background within the point-spread function is $\sim 10^{2}\text{-}10^3\text{ photons/km}^2/\text{yr}$, but only $\sim 2\text{-}20\text{ photons/km}^2$ in a one-week window. A burst search also avoids having to separate a box-spectrum signal from the bright and poorly modeled steady emission of the Galactic Center.

The transient and diffuse searches are complementary, and both should be pursued. The WD and NS populations near the Galactic Center are highly uncertain. Moreover, depending on the scattering optical depth and lifetime of the mediators, they may escape a WD but not an NS or the other way around. Due to this model dependence, constraints on WD bursts need not apply to NS bursts and vice versa.

\begin{figure*}[t!]
    \centering
     \includegraphics[width=0.49\linewidth]{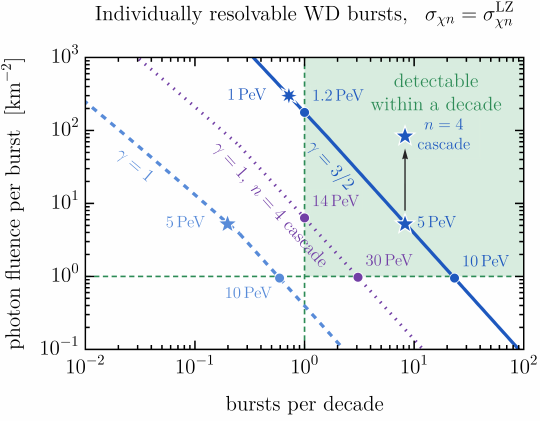}
    \includegraphics[width=0.495\linewidth]{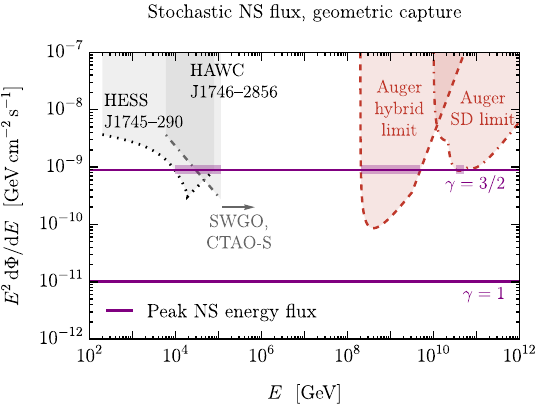}
    \caption{Detection prospects for dark matter annihilation bursts from compact objects. Here we assume the dark matter mediator decays into photons before reaching the Earth.\footnote{Photon attenuation and limits from HAWC observation of the Sun can be avoided with suitable mediator decay lengths.} \textit{Left: resolvable white dwarf bursts}. Photon fluence per burst at Earth vs the expected number of bursts per decade from white dwarfs within 100 pc of Sgr A$^*$. Each curve traces how these quantities change as the dark matter mass $m_\chi$ is varied; filled circles and star symbols mark $m_\chi$ values. The solid and dashed curves are the minimal model for dark matter profile with inner slope $\gamma=3/2$ and $\gamma=1$. The dotted curve is $\gamma=1$ with $n=4$ step cascade, which multiplies the photon count by $2^4$ and lowers the photon energies by the same factor. The shaded region is where a $\text{km}^2$ scale gamma-ray detector would expect at least one burst per decade with a fluence of at least 1 photon per $\text{km}^2$. Stars $\star$ and \ding{84} mark, respectively, the \textit{reference} ($m_\chi=5\PeV$) and \textit{brighter, rarer} ($m_\chi=1\PeV$) benchmarks presented in Sec.~\ref{ss:WDbursts}. Each burst lasts $\sim$1 week-7 months and has photon spectrum that peaks at $m_\chi$ (or $m_\chi/2^n$ with cascades); the astrophysical background while the burst lasts is negligible at these energies. \textit{Right: stochastic neutron star flux.} The purple solid lines show the predicted \textit{peak} NS energy flux, which is reached at energy $m_\chi$ and is independent of $m_\chi$, of the aggregate emission from neutron stars near the Galactic Center for geometric capture, $\sigma_{\chi n}\gtrsim \sigma_{\chi n}^{\rm geo}$; the flux scales as $\propto \sigma_{\chi n}$ for $\sigma_{\chi n}\lesssim \sigma_{\chi n}^{\rm geo}$. Gray shadings mark fluxes above the measured Galactic Center emission by HESS  (where available, or its upper limit)  \cite{HESS:2016pst} and HAWC \cite{Albert:2024aaa}, and red shading marks the region excluded by Auger's hybrid (surface+fluorescence) \cite{PierreAuger:2016ppv} as well as Auger's all-sky surface-detector search for $\gamma=3/2$ \cite{PierreAuger:2022aty}. The bands on the $\gamma=3/2$ line show where the predicted NS signal exceeds these limits. The arrow marks the energy range that upcoming southern observatories, SWGO and CTAO-South will probe.}
    \label{fig:results}
\end{figure*}

\subsection{Resolvable Gamma-Ray Bursts from White Dwarfs}
\label{ss:WDbursts}

Cold NSs can burst frequently but release little energy per burst. If all $\sim 10^9$ Galactic NSs had $T_\star=1\eV$ and the capture condition near the Sun, then the collective burst rate would be  $\Gamma_{\rm NS,burst}\sim 4\times 10^5\text{ yr}^{-1}(m_\chi/\PeV)^{3/2}$. The nearest NS burst expected within a decade occurs at a distance $d_{\rm min}\sim 40\text{ pc}(m_\chi/\PeV)^{-1/2}$ and yields only $\sim 0.2\text{ photons}/\text{km}^2(m_\chi/\PeV)^{-3/2}$. Warm NSs produce stronger bursts but repeat less often. We therefore focus on WDs as the more promising sources of individually resolvable transients.\footnote{If the neutron star matter is fully paired, individual NS bursts might be detectable; see Sec.~\ref{ss:crystalandpairing}.}

The WD population within $r\lesssim 100\text{ pc}$ of Sgr A$^*$ produces $\approx 7\times 10^{-3}\text{ burst/decade}\left(m_\chi/\PeV\right)^{1.9}$ for $\gamma=1$ and $\approx 0.6\text{ burst/decade}\left(m_\chi/\PeV\right)^{3/2}$ for $\gamma=3/2$. For $\gamma=1$ the rate grows faster than $t_{\rm sg}^{-1}\propto m_\chi^{3/2}$ because the radius within which WDs reach self-gravitation grows with $m_\chi$. For $\gamma=3/2$ most of the rate comes from the inner few parsecs, so is sensitive to the inner cutoff, which we take to be $r_{\rm min}=0.1\text{ pc}$. A WD burst at a distance $d_\star=8\text{ kpc}$ delivers a photon fluence
\begin{align}
    \mathcal{F}_{\text{1 WD burst}}=\frac{2M_\chi^{\rm sg}/m_\chi}{4\pi d_\star^2}\sim &300\text{ km}^{-2}\left(\frac{m_\chi}{\PeV}\right)^{-5/2}\,.
\end{align}
Thus, there is a trade-off between fluence and rate: lighter DM yields  higher fluence but lower rate.

At energies around PeV, the astrophysical background is negligible, so detection is limited by event count. As a practical criterion for detection, we require a population burst rate $\gtrsim 1\text{ burst/decade}$ and a fluence $\gtrsim 1\text{ km}^{-2}$, so that a $\text{km}^2$-scale wide-field gamma-ray array can expect to catch a burst within a decade.\footnote{Detection is, of course, still possible if one is lucky. For example, a burst occurring once per millennium at the population level has a $\sim 1\%$ chance of falling within a given decade.}. Both conditions are met for $\gamma=3/2$ and $1\PeV\lesssim m_\chi\lesssim 10\PeV$. For $\gamma=1$ the population rate falls below 1 burst/decade at all masses that yield fluence $\gtrsim 1\text{ km}^{-2}$. With $n$ extra cascade steps, the fluence condition relaxes to 
$m_\chi\lesssim 10\PeV\times 2^{0.4n}$. This opens a detectable window $15\PeV\lesssim m_\chi\lesssim 10\PeV\times 2^{0.4n}$ for $\gamma=1$ once $n\geq 2$, and extends the upper end of the $\gamma=3/2$ mass range by the same factor. These points are summarized in Fig.~\ref{fig:results}.

We illustrate the range of possible single-burst signals with several benchmarks for the benchmark WD at the Galactic Center, $d_\star=8\text{ kpc}$. Unless otherwise stated, we assume the \textit{reference} assumptions: $\chi$ is all of the DM $f_\chi=1$, $n=0$ (no additional cascade steps), $m_\chi=5\PeV$, $\sigma_{\chi n}=\sigma_{\chi n}^{\rm LZ}$, and $\left<\sigma v\right>_{\rm ann}=8\times 10^{-54}\text{ cm}^3/\text{s}$.  For each benchmark we give the arriving photon fluence, the burst duration, and the burst rate of the Galactic population, for $\gamma=1$ ($\gamma=3/2$). 
\begin{itemize}
    \item \textit{Reference.---}Each burst delivers a fluence of
    $5\text{ photons/km}^2$ with energies up to 5 PeV over $2\text{ weeks}$, at a rate of $0.2(8)\text{ bursts/decade}$.
    \item \textit{Brighter, rarer:} $m_\chi=1\PeV$, $\left<\sigma v\right>_{\rm ann}=2\times 10^{-52}\text{ cm}^3/\text{s}$.---Lowering $m_\chi$ raises the fluence as $m_\chi^{-5/2}$ at the cost of lower rate. This gives
    $300\text{ photons/km}^2$ with energies up to 1 PeV over 2 weeks, at a rate of $0.007(0.7)\text{ bursts/decade}$. 
    \item \textit{Subcomponent:} $f_\chi=3\times 10^{-3}$, $\sigma_{\chi n}=f_\chi^{-1}\sigma_{\chi n}^{\rm LZ}$, $\left<\sigma v\right>_{\rm ann}=3\times 10^{-51}\text{ cm}^3/\text{s}$.---Making $\chi$ a subdominant DM component relaxes direct-detection limits, allowing a larger $\sigma_{\chi n}$ and hence a shorter $t_{\rm drag}$. Since the sub-geometric WD capture rate scales as $\dot{M}_\chi^{\rm cap}\propto f_\chi\sigma_{\chi n}$, the fluence and rate are unchanged. This gives $5\text{ photons/km}^2$ with energies up to 5 PeV over about $1\text{ hr}$, at a rate of $0.2(8)\text{ bursts/decade}$.
    \item \textit{Cascade:} $n=4$.---Each additional cascade step doubles the number of photons and halves their energies. This gives
    $80\text{ photons/km}^2$ with energies up to 0.3 PeV over 2 weeks, at a rate of $0.2(8)\text{ bursts/decade}$.
\end{itemize}
These are the all-sky burst rates. Detected rates must further account for sky coverage, duty cycle, and event-selection efficiency.

Wide-field monitoring is important for catching these rare transients. Imaging air Cherenkov telescopes (IACTs) provide sensitive pointed observations, but their limited duty cycle and observing time on the Galactic Center reduce the probability of catching a burst.\footnote{HESS has a favourable southern location, whereas VERITAS and MAGIC in the Northern Hemisphere see the Galactic Center only at large zenith angles.} Wide-field water Cherenkov telescopes operate with $\mathcal{O}(1)$ duty cycle and observe Galactic Center transits daily. Their effective areas are in the range $A_{\rm eff}\sim 10^{5\text{-}6}\text{ m}^2$, set by the size of the shower pool. However, existing facilities are located in the Northern Hemisphere.\footnote{HAWC sees the Galactic Center at a zenith angle $\approx 48^\circ$. LHAASO sees it at $\gtrsim 58^\circ$, outside its standard analysis range, $\lesssim 50^\circ$.} The Pierre Auger Observatory has by far the largest collecting area, $\sim 3000\text{ km}^2$, and sees the Galactic Center close to zenith, but it probes much higher gamma-ray energies, for which the expected fluence is considerably lower.

Past gamma-ray transient searches include searches by CYGNUS \cite{PhysRevLett.71.2524}, Tibet AS$\gamma$ \cite{1995ICRC....2..112A}, Whipple \cite{Linton:2006yu}, Milagro \cite{Abdo:2014apa}, HESS \cite{Glicenstein:2013vha,HESS:2023zzd}, VERITAS \cite{Archambault:2017asc}, HAWC \cite{HAWC:2019wla},  and LHAASO \cite{LHAASO:2025kyn}. Many of these searches were optimized for evaporating primordial black holes (PBHs) and targeted relatively low energy gamma-rays $\sim 0.1-100 \TeV$ and durations of $10^{-3}-10^2$ s. The WD bursts predicted here occupy a different region of search space: they can peak at energies orders of magnitude higher, last weeks to months or longer (or shorter for a subdominant component), and preferentially originate from the inner Galaxy. In that region, existing data have barely been examined.

Archival searches for gamma-ray transients can be extended in duration, energy, and exposure without new observations, and could reveal not only DM bursts but also other transients that no current search is designed to find. Beyond that, upcoming southern observatories are particularly well-suited to our signals. CTAO-South will provide sensitive pointed observations reaching up to $\sim 300\TeV$, while SWGO is designed to monitor the southern sky over a wide field of view at energies extending toward the PeV scale. CTAO-South and SWGO are expected to detect the diffuse gamma-ray emission from the Galactic Center region in less than 50 hours and about a year, respectively \cite{CTAConsortium:2017dvg,SWGO:2025taj}. Above the SWGO energy range, no planned instrument except the Pierre Auger Observatory views the Galactic Center well, leaving the PeV-EeV range toward the Galactic Center unprobed in the near future. Dedicated searches for bursts predicted here should target the Galactic Center and extend archival searches to time windows of hours and longer and to higher photon energies.

\subsection{Stochastic Gamma-Ray Flux from Neutron Stars}
\label{ss:NSbursts}

When individual bursts give less than one photon in a detector, they cannot be resolved one by one, but a sufficiently numerous population produces a stochastic signal that appears approximately steady. NSs dominate this steady signal because they typically capture DM faster than WDs. Here we take $T_\star=1\eV$, representative of old isolated NSs. The core temperature enters only through the self-gravitation threshold, and at this temperature all DM masses of interest reach self-gravitation well within the stellar age.

For our population model, we can separate the signal into a \textit{point-like} component within $\lesssim 0.1^\circ$ of Sgr A$^*$  ($r\lesssim 15\text{ pc}$, essentially the nuclear star cluster) and an \textit{extended} component within $\sim 0.1^\circ\text{-}1^\circ$ ($15\text{ pc}\lesssim r\lesssim 150\text{ pc}$). Their energy fluxes peak at
\begin{align}
    \left. E^2\frac{d\Phi^{\rm (point)}_{\rm NS}}{dE}\right|_{E\approx m_\chi}&\sim 
        1\times 10^{-11}(9\times 10^{-10})\,\text{GeV}\,\text{cm}^{-2}\text{s}^{-1}\,,\label{eq:Phipoint}\\
   \left. E^2\frac{d\Phi^{\rm (ext)}_{\rm NS}}{dE}\right|_{E\approx m_\chi}&\sim 
        1\times 10^{-11}(1\times 10^{-10})\,\text{GeV}\,\text{cm}^{-2}\text{s}^{-1} \,,\label{eq:Phiextended}
\end{align}
for $\gamma=1\,(3/2)$. These energy fluxes are independent of $m_\chi$ and $\sigma_{\chi n}$ in the geometric capture regime, and scale as $\propto \sigma_{\chi n}$ for $\sigma_{\chi n}\lesssim \sigma_{\chi n}^{\rm geo}\approx 5\times 10^{-45}\text{ cm}^2(m_\chi/\PeV)$. Below the peak at $E=m_\chi$, the spectrum has the form $E^2d\Phi_{\rm NS}/dE\propto E^2\Theta(m_\chi-E)$. As noted in Sec.~\ref{ss:burstingpopulation}, the burst rate per logarithmic radius scales as $d\Gamma_{\rm burst}/d\ln r\propto r^{1.2-\gamma}$, and this translates to a weak dependence on the angular-region chosen. Restricting the extended component to $r\lesssim 150\text{ pc}$ makes these estimates conservative.

For a fixed capture rate, the time-averaged energy flux predicted by our scenario equals that of capture-annihilation equilibrium \cite{Leane:2021ihh}. This holds as long as many bursts occur during the observation time, which is the case for NS bursts. Our capture rates and annihilation fluxes agree within $\mathcal{O}(1)$ factors with the capture-annihilation equilibrium analysis of Ref.~\cite{Leane:2021ihh}; see Appendix.~\ref{a:annihilationcomparison}. The main difference is that the bursting scenario studied here generates the same luminosity at a much smaller $\left<\sigma v\right>_{\rm ann}$. Limits or projected reach derived under the capture-annihilation assumption therefore extend from $\left<\sigma v\right>_{\rm ann}=\left<\sigma v\right>_{\rm ann}^{\rm cap=ann}$ down to  $\left<\sigma v\right>_{\rm ann}^{\rm BH}$ (or the degeneracy threshold), provided $t_{\rm sg}\lesssim 10\text{ Gyr}$ for the contributing stars and the astrophysical and model assumptions match. At sufficiently high DM masses, the unitarity bound lies below the capture-annihilation threshold, so the allowed annihilation cross sections all lead to bursts, which makes our bursting analysis especially relevant.

The Galactic Center is known to have some gamma-ray emission. HESS detected a central point source, HESS J1745-290, within $0.1^{\circ}$ of Sgr A$^*$ \cite{HESS:2016pst}. Its energy flux is $E^2d\Phi_{J1745-290}/dE\approx 3\times 10^{-9}\GeV\text{cm}^{-2}\text{s}^{-1}(E/\TeV)^{-0.14}e^{-E/10.7\TeV}$ at $E=0.2\text{-}19$ TeV. HESS also detected diffuse emission without cutoff in a  $0.15^\circ\text{-}0.45^\circ$ annulus around Sgr A$^*$. HAWC observed the region at higher energies as a single source, HAWC J1746-2856, of radius $0.46^\circ$ that contains the HESS point sources J1745-290 and J1746-285 \cite{Albert:2024aaa}; after subtracting these point sources, the HAWC flux is slightly higher than the HESS diffuse flux, but the two are consistent within error bars. The best-fit spectrum of HAWC J1746-2856 (including the two point sources) at $E=6\text{-}114\TeV$ is  $E^2d\Phi_{J1746-2856}/dE\approx 1\times 10^{-9} \GeV\text{cm}^{-2}\text{s}^{-1}(E/26\TeV)^{-0.88}$.

For $\gamma=3/2$, our predicted peak energy fluxes are $9\times 10^{-10}\GeV\text{cm}^{-2}\text{s}^{-1}$ and $1\times 10^{-9}\GeV\text{cm}^{-2}\text{s}^{-1}$ in the HESS point-source and HAWC regions, respectively. They exceed the HESS J1745-290 flux for $8\TeV\lesssim m_\chi\lesssim 80\TeV$ (above 19 TeV we use the HESS $2\sigma$ upper limits) \footnote{This mass range is narrower than that of Ref.~\cite{Leane:2021ihh}, likely due to the differences in the assumed NS population and the angular regions over which the gamma-ray signal is integrated. See also Appendix.~\ref{a:annihilationcomparison}.}, and the HAWC flux for $30\TeV\lesssim m_\chi\lesssim 110\TeV$. The HESS annulus does not provide additional sensitivity because it excludes the central $\lesssim 0.15^\circ$ region, where most of the $\gamma=3/2$ NS signal is concentrated. For $\gamma=1$ the signal fluxes are below all three data sets. Within the specified mass ranges, these experiments \textit{probe} $\sigma_{\chi n}$ below $\sigma_{\chi n}^{\rm LZ}$ down to the geometrical capture threshold $\sigma_{\chi n}^{\rm geo}$, and below it until the signal energy flux, which then scales as $\left.E^2d\Phi_{\rm NS}/dE\right|_{E=m_\chi}\propto \sigma_{\chi n}/\sigma_{\chi n}^{\rm geo}$, falls below the data. A non-observation of the signal does not \textit{exclude} these scattering cross sections in general. It excludes them only in combination with a suitable mediator that decays into photons with a sizable branching ratio before reaching the Earth. The constraints are therefore model dependent, and we regard our predicted fluxes primarily as discovery targets. The upcoming southern observatories, CTAO-South and SWGO, will extend the reach to $\sim 300\TeV$ and toward the PeV scale, respectively.

At still higher energies, the Pierre Auger Observatory \cite{Savina:2021cva,Rautenberg:2021vvt} is the only existing detector that probes the stochastic NS signal from the Galactic Center.\footnote{The highest-energy photon detected to date has an energy of approximately 1.4 PeV, observed by LHAASO from the Cygnus region \cite{LHAASO:2021gok}. While no definitive photon detections have been reported above PeV, upper limits on the ultra-high-energy (UHE) gamma-ray flux have been set by EAS-TOP \cite{EAS-TOP:1996nfx}, CASA-MIA \cite{CASA-MIA:1997tns}, EAS-MSU \cite{Fomin:2013mia,Fomin:2014ura,Fomin:2017ypo}, KASCADE \cite{Schatz:2003aw,KASCADEGrande:2017vwf}, Telescope Array \cite{TelescopeArray:2013yze, TelescopeArray:2018rbt}. However, none of these constrains emission from the Galactic Center.} Using hybrid data from its fluorescence and surface detectors, Auger has searched for photons between 0.2 and 3.2 EeV from within $1^\circ$ of Sgr A$^\star$ and found no excess.\footnote{Attenuation due to pair-production on CMB is negligible in this energy range. It is strongest near $\sim \PeV$, where the attenuation length is about $\mathcal{O}(10)$ kpc, and lengthens to $\gtrsim 100\text{ kpc}$ at $\gtrsim 100\PeV$ energies \cite{PierreAuger:2016ppv}.} It sets a 95\% confidence level limit $\int_{0.2\text{ EeV}}^{3.2\text{ EeV}}dE\,d\Phi/dE\lesssim 0.03\text{ km}^{-2}\text{yr}^{-1}$  \cite{PierreAuger:2016ppv}. For $\gamma=3/2$, the integral of the predicted NS box spectrum exceeds this limit for $m_\chi=10^8\text{-}5\times 10^9\GeV$; see Fig.~\ref{fig:results}.\footnote{This Auger limit was derived for a power-law spectrum. The actual limit on our signal spectrum may differ by an $\mathcal{O}(1)$ factor.} Above 10 EeV, showers are large enough for Auger's surface detector alone to separate photons from hadrons efficiently. Its all-sky search limits the flux as $\int_{\{10,20,40\}\text{ EeV}}^{\infty}dE\,d\Phi/dE\lesssim \{2\times 10^{-3}, 3\times10^{-4}, 2 \times10^{-4}\}\text{ km}^{-2}\text{yr}^{-1}$\cite{PierreAuger:2022aty}. The combined surface-detector limit is marginally sensitive to the $\gamma=3/2$ NS signal at $m_\chi\sim 10\text{ EeV}$; see Fig.~\ref{fig:results}. Note that these are limits on the all-sky diffuse flux. A dedicated search toward the Galactic Center would reduce the background, thus improving the reach. Auger's growing exposure and its AugerPrime upgrade, which improves photon-hadron discrimination, will extend these reaches \cite{Castellina:2019irv}.

\subsection{Neutrino Signals}
\label{ss:neutrino}

If the mediators decay into neutrinos, $\phi\rightarrow \nu\bar{\nu}$, the single WD burst fluences found in Sec.~\ref{ss:WDbursts} translate to fewer than one event per burst in  IceCube or KM3NeT. Even the \textit{brighter, rarer} benchmark which yields a fluence of $300\text{ neutrinos/km}^2$ results in only about 0.05 events for the effective area $A_{\rm eff}\sim 100\text{ m}^2$ of a $\text{km}^3$ detector at $\sim 1\PeV$ \cite{IceCube:2016tpw}. In the minimal model adopted here, individual bursts are therefore unlikely to be resolved in neutrinos alone. If the model produces both photons and neutrinos, a gamma-ray burst candidate can nevertheless define narrow time and direction windows for correlated neutrino searches, suppressing the astrophysical and atmospheric backgrounds for neutrino searches.

For the stochastic signal from NS, the sum of the energy fluxes obtained in Eq.~\eqref{eq:Phiextended} and Eq.~\eqref{eq:Phipoint}, $2\times 10^{-11}(1\times 10^{-9})\GeV\text{ cm}^{-2}\text{s}^{-1}$ for $\gamma=1(3/2)$ is below (comparable to) the astrophysical neutrino background within $10^\circ$ of Sgr A$^*$, near 300 TeV, $E^2d\Phi_{\nu,\rm bg}/dE\sim 4\times 10^{-9}\text{ GeV cm}^{-2}\text{s}^{-1}(E/300\TeV)^{-0.7}$. However, the main limitation is the expected number of events rather than the background.\footnote{Previous studies that found this signal detectable relied on either optimistic signal fluxes or optimistic detection criteria; see Appendix.~\ref{a:annihilationcomparison}.}  IceCube sees the Galactic Center above the horizon, where atmospheric muons are major background. KM3NeT sees it below the horizon for part of each day, allowing the Earth to suppress atmospheric muons. At $\gtrsim 100\TeV$ energies, however, the Earth also attenuates most neutrinos. Next-generation instruments with larger effective areas, such as IceCube-Gen2, PUEO, and GRAND, may improve the prospects.

\subsection{Signatures in the Host Star}
\subsubsection{Transient Heating in Neutron Stars}
\label{ss:transientheating}

The energy deposited inside the star by the burst, through drag or through annihilation into short-lived mediators or directly into SM particles, may heat the host appreciably. Heating by DM annihilation in the capture-annihilation equilibrium regime has been studied as a potential probe of DM in a NSs \cite{Baryakhtar:2017dbj,Kouvaris:2007ay}. The temporal concentration of the annihilation in our scenario offers a distinctive possibility in which the heating is transient but stronger. Although the surface temperature response of the NS need not follow the annihilation light curve, as heat conduction and capacity can broaden the heating signal, this can make the heating more observable.

For our benchmark NS with unpaired protons, we find that a single burst changes the temperature of its host by $\Delta T_\star/T_\star\sim 10^{-4}$ for $T_\star\sim 1\eV$ even if the entire burst energy, $E_{\rm burst}\sim 2\times 10^{33}\text{ erg}$ at $m_\chi=1\PeV$, is deposited inside the NS, with heat capacity $C_V/T=2\times 10^{29}\text{ erg}\,\text{K}^{-2}$. Thus the heating will be averaged over many bursts and the signal will resemble that in the capture-annihilation equilibrium case. 

The situation is different in a fully paired NS core (Sec.~\ref{ss:crystalandpairing}). In that case, the burst energy is much higher, $E_{\rm burst}=2\times 10^{44}\text{ erg}(\Delta/0.1\MeV)^3$. At the same time, the nucleon heat capacity is exponentially suppressed, leaving only the contribution from electrons, $C_V^{(e)}/T\sim 3\times 10^{28}\text{ erg}\text{K}^{-2}$. The NS surface temperature $T_{\rm sur}$ takes about $1\text{-}10\text{ yr}$ to respond to the heat deposition, a delay set by heat diffusion through the crust. Once spread over the NS core, the deposited energy raises the core temperature to $T_\star\sim 10^8\text{ K}$, corresponding to a surface temperature of $T_{\rm sur}\sim 10^{6}\text{ K}$ \cite{Tanin:2026crp,1982ApJ...259L..19G}, more than two orders of magnitude above the $T_{\rm sur}$ from steady DM heating. The cooling down back to $T_{\rm sur}\sim 10^4\text{ K}$, mainly through surface photon emission, takes $t_{\rm cool}\sim 0.2\text{ Myr}$.

Our mechanism thus predicts that a small fraction, $\sim t_{\rm cool}/t_{\rm sg}\sim 10^{-5}$, of old NSs near the Galactic Center are anomalously warm. These NSs are unlikely to be found among the nearby NSs that can be targeted with infrared or X-ray telescopes \cite{Guillot:2019ugf,Raj:2024kjq,Chatterjee:2022dhp,Tanin:2026crp}. Even if the burst occurred while an NSs was near the Galactic Center and this NS then gets kicked out, it would have cooled down by the time it gets close to the Earth.

\subsubsection{Thermonuclear Runaway in White Dwarfs}
\label{ss:thermonuclearwhitedwarf}

Even if all annihilation products escape, drag deposits the blob's kinetic energy $E_{\rm drag}\sim (3T_{\rm ann}/2)(M_\chi^{\rm sg}/m_\chi)$ into the stellar core. Most of this energy is released within a region of size $\sim r_{\rm ann}$ during the final $t_{\rm drag}$ before the burst. In a WD, sufficiently concentrated heating could trigger a thermonuclear runaway \cite{Graham:2015apa,Graham:2018efk,Janish:2019nkk,Acevedo:2019gre}.\footnote{The same heating also raises the temperature of the stellar medium surrounding the blob, which can affect the drag in the final stages of the collapse. We leave a self-consistent treatment of this backreaction on the drag to future work.} In the parameter space of interest, $t_{\rm drag}$ is longer than the conduction time out of $r_{\rm ann}$, so the temperature profile during the final drag time follows from steady-state heat transport, $-4\pi r^2\kappa dT/dr\sim E_{\rm drag}/t_{\rm drag}$, where $\kappa=c_\kappa T$ is the heat conductivity of the WD, with $c_\kappa\sim \pi^2n_e/(3Z\alpha^2E_F^2)\sim 3\times 10^{8}\text{ erg}\text{ cm}^{-1}\text{s}^{-1}\text{K}^{-2}$. Integrating the heat transport equation gives the temperature in the heated region $T_{\rm heat}\sim \sqrt{E_{\rm drag}/(t_{\rm drag}c_\kappa r_{\rm ann})}$. To avoid ignition, one may require  $T_{\rm heat}\lesssim T_{\rm ign}(r_{\rm ann})$, where $T_{\rm ign}(r)=10^9\text{ K}(r/\text{cm})^{0.11}(\rho_\star/2\times 10^9\text{ g/cm}^3)^{-0.15}$ is the ignition threshold for a heated carbon-oxygen region of size $r$ \cite{1992ApJ...396..649T}. Smaller annihilation cross sections allow the blob to contract further before annihilation, concentrating the deposited energy into a smaller region, so avoiding ignition would impose a lower bound $\left<\sigma v\right>_{\rm ann}\gtrsim \left<\sigma v\right>_{\rm ann}^{\rm ign}$.

The ignition threshold of Ref.~\cite{1992ApJ...396..649T} was derived for core densities $\gtrsim 10^8\text{ g/cm}^3$, and its extrapolation to the $\rho_\star\sim 10^6\text{ g/cm}^3$ of our benchmark is uncertain. Moreover, at such low densities the critical size for initiating a detonation become considerably larger, and so a local runaway may fail to detonate the WD \cite{seitenzahl2009spontaneous}. Since both the ignition criterion and its outcome are uncertain at the low density of our benchmark WD, we do not impose this bound. Imposing it would remove some of the shorter bursts but leave a substantial part of the bursting window in which the bursts are still detectable. If ignition does blow up the star, the resulting supernova would itself be a signature of captured DM, as studied in Refs.~\cite{Graham:2015apa,Graham:2018efk,Janish:2019nkk,Acevedo:2019gre}.

\section{Discussion and Conclusion}
\label{s:conclusion}

Dark matter with a small annihilation cross section can accumulate in compact objects until it collapses under its own gravity. The collapse concentrates the dark matter to such high densities that annihilation becomes efficient even for extremely small cross sections. We have shown that over a broad range of cross sections, the collapsing dark matter annihilates in a burst before a black hole can form. If the annihilation produces long-lived mediators that decay into Standard Model particles, the bursts become potentially observable. Each star's time-averaged luminosity is still set by its dark matter capture rate, but the emission is concentrated into bursts that can stand out against persistent backgrounds.

White dwarfs tend to produce rare, intense bursts that may be resolved individually. The most promising bursts last weeks to months and come from the inner Galaxy. For a sufficiently cuspy dark matter profile, they are potentially detectable for masses around 1-10 PeV, or over a wider range if the mediator decays through a cascade. Most gamma-ray transient searches thus far are optimized for millisecond to minute bursts from evaporating primordial black holes. Our results motivate extending them to longer durations, higher energies, and greater exposure toward the Galactic Center, both in the archival data and with upcoming southern observatories, such as CTAO-South and SWGO.

Under our benchmark assumptions, neutron stars produce frequent, weak bursts that add up to an approximately steady signal, with the same time average as in capture-annihilation equilibrium. Within the bursting regime, a tiny annihilation cross-section therefore does not weaken the signal; it merely redistributes the same emission in time. Existing limits and projections derived assuming capture-annihilation equilibrium thus extend to cross sections far below the equilibrium threshold, down to the black hole formation threshold, provided self-gravitation is reached within the stellar lifetime. For a sufficiently cuspy dark mater profile, existing Galactic Center observations already probe this signal at scattering cross sections well below the direct-detection limits. Besides HESS, whose data were previously analyzed under the capture-annihilation equilibrium assumption \cite{Leane:2021ihh}, these include HAWC and the Pierre Auger Observatory. SWGO and CTAO-South, together with Auger's growing exposure and upgrade, will extend this reach. Neutrino signals are much harder to detect because the smaller effective areas of neutrino detectors limit the number of events even where astrophysical backgrounds are small.

Our main analysis assumes a benchmark neutron star with paired neutrons but unpaired protons, as expected in certain neutron star interior models for a sufficiently dense core \cite{Baldo:2007jx,Sedrakian:2018ydt}. The neutron-star signals may change qualitatively if the matter in the neutron star core is fully paired. Dark matter thermalization can then stall once its kinetic energy becomes too small to break pairs. This increases the self-gravitating mass threshold by many orders of magnitude and turns neutron stars into rare, intense burst sources. Individual bursts could then last only seconds and heat their host appreciably. We estimated the basic properties of these bursts in Sec.~\ref{ss:crystalandpairing} and \ref{ss:transientheating}, and leave a detailed study to future work.

The mechanism is particularly relevant to ultraheavy particle dark matter, whose annihilation cross section is strongly limited by unitarity and whose low number density further suppresses halo annihilation. By accumulating dark matter over long times and concentrating it through self-gravitating collapse, compact objects probe scattering cross sections below the terrestrial direct-detection limits, and annihilation cross sections far below the unitarity bound and the reach of halo searches.

Our predictions depend on the uncertain compact-object population near the Galactic Center and on the inner slope of the dark matter profile. A more complete treatment should include realistic distributions of stellar masses, ages, compositions, and cooling histories, and could extend to red giants and Population III stars. The regime where self-gravity matters before the captured dark matter thermalizes ($t_{\rm th}\gg t_{\rm sg}$) and the regime where the dark matter becomes degenerate during the collapse remain to be explored.

The particle physics theory space that can produce bursts is likely large, and different choices of dark matter microphysics can change the signals substantially. A velocity-dependent annihilation cross section, which is suppressed while the captured dark matter is slow and enhanced as the blob collapses and heats, may realize the scenario more naturally. Mediator bremsstrahlung by the blob could accelerate its collapse, shortening the bursts, possibly into the barely explored regime of ultrashort bursts \cite{Kaplan:2024dsn,3096771,UGRBs}. Further variations include $3\rightarrow 2$ reactions, inelastic scatterings, long range forces, macroscopic dark matter, partially asymmetric dark matter, and dark matter coupled only to electrons \cite{Griest:1990kh,Kouvaris:2018wnh,Hochberg:2014dra,Petraki:2014uza,Jacobs:2014yca,Graesser:2011wi,Graham:2025gtd, Kaplan:2024dsn, Fedderke:2024hfy,Fox:2008kb,Joglekar:2019vzy}.

The broad range of possible burst durations, energy spectra, and rates favors broad, systematic transient searches rather than searches tailored to a specific model \cite{Kaplan:2024dsn}. Candidate events, should any appear, would then point to the region of theory space worth exploring.

\section*{Acknowledgements}
We thank Bei Zhou for useful discussion. E.H.T. is supported by NSF Physics Frontier Center grant PHY-2020275, NSF grant PHY-2310429, Simons Investigator Award No. 824870, the Gordon and Betty Moore Foundation Grant GBMF7946. The research activities of N.H.N. are supported in part by the U.S. National Science Foundation under Grant PHY-2514896 and the Simons Investigator Grant No. 14492. We used ChatGPT and Claude to generate Fig.~\ref{fig:chronology} and to help edit the manuscript's prose.

\clearpage

\bibliography{references}

@article{Dubey:2026jfa,
    author = "Dubey, Abhishek and Das, Deep Jyoti and Saha, Akash Kumar",
    title = "{Too Heavy to Hide: Gamma-Ray Constraints on Annihilating Dark Matter beyond Unitarity}",
    eprint = "2606.09976",
    archivePrefix = "arXiv",
    primaryClass = "hep-ph",
    month = "6",
    year = "2026"
}

@article{Hu:2023iex,
    author = "Hu, Xiao-Song and Zhu, Ben-Yang and Liu, Tian-Ci and Liang, Yun-Feng",
    title = "{Constraints on the annihilation of heavy dark matter in dwarf spheroidal galaxies with gamma-ray observations}",
    eprint = "2309.06151",
    archivePrefix = "arXiv",
    primaryClass = "astro-ph.HE",
    doi = "10.1103/PhysRevD.109.063036",
    journal = "Phys. Rev. D",
    volume = "109",
    number = "6",
    pages = "063036",
    year = "2024"
}

@article{Boehm:2025qro,
    author = "Boehm, Celine and Laha, Ranjan and Maity, Tarak Nath",
    title = "{LHAASO galactic plane {\ensuremath{\gamma}}-rays strongly constrain heavy dark matter}",
    eprint = "2509.07982",
    archivePrefix = "arXiv",
    primaryClass = "hep-ph",
    doi = "10.1088/1475-7516/2026/09/032",
    journal = "JCAP",
    volume = "09",
    pages = "032",
    year = "2026"
}

@article{LZ:2024psa,
    author = "Aalbers, J. and others",
    collaboration = "LZ",
    title = "{New constraints on ultraheavy dark matter from the LZ experiment}",
    eprint = "2402.08865",
    archivePrefix = "arXiv",
    primaryClass = "hep-ex",
    reportNumber = "FERMILAB-PUB-24-0015-TD",
    doi = "10.1103/PhysRevD.109.112010",
    journal = "Phys. Rev. D",
    volume = "109",
    number = "11",
    pages = "112010",
    year = "2024"
}

@article{XENON:2023iku,
    author = "Aprile, E. and others",
    collaboration = "XENON",
    title = "{Searching for Heavy Dark Matter near the Planck Mass with XENON1T}",
    eprint = "2304.10931",
    archivePrefix = "arXiv",
    primaryClass = "hep-ex",
    doi = "10.1103/PhysRevLett.130.261002",
    journal = "Phys. Rev. Lett.",
    volume = "130",
    number = "26",
    pages = "261002",
    year = "2023"
}

@article{DEAPCollaboration:2021raj,
    author = "Adhikari, P. and others",
    collaboration = "(DEAP Collaboration){\textdaggerdbl}, DEAP",
    title = "{First Direct Detection Constraints on Planck-Scale Mass Dark Matter with Multiple-Scatter Signatures Using the DEAP-3600 Detector}",
    eprint = "2108.09405",
    archivePrefix = "arXiv",
    primaryClass = "astro-ph.CO",
    doi = "10.1103/PhysRevLett.128.011801",
    journal = "Phys. Rev. Lett.",
    volume = "128",
    number = "1",
    pages = "011801",
    year = "2022"
}

@article{Bernabei:1999ui,
    author = "Bernabei, R. and others",
    title = "{Extended limits on neutral strongly interacting massive particles and nuclearites from NaI(Tl) scintillators}",
    doi = "10.1103/PhysRevLett.83.4918",
    journal = "Phys. Rev. Lett.",
    volume = "83",
    pages = "4918--4921",
    year = "1999"
}

@article{Bhoonah:2020fys,
    author = "Bhoonah, Amit and Bramante, Joseph and Courtman, Brian and Song, Ningqiang",
    title = "{Etched plastic searches for dark matter}",
    eprint = "2012.13406",
    archivePrefix = "arXiv",
    primaryClass = "hep-ph",
    doi = "10.1103/PhysRevD.103.103001",
    journal = "Phys. Rev. D",
    volume = "103",
    number = "10",
    pages = "103001",
    year = "2021"
}

@article{Carney:2022gse,
    author = "Carney, Daniel and others",
    title = "{Snowmass2021 cosmic frontier white paper: Ultraheavy particle dark matter}",
    eprint = "2203.06508",
    archivePrefix = "arXiv",
    primaryClass = "hep-ph",
    reportNumber = "FERMILAB-PUB-22-160-T",
    doi = "10.21468/SciPostPhysCore.6.4.075",
    journal = "SciPost Phys. Core",
    volume = "6",
    pages = "075",
    year = "2023"
}

@article{Bhoonah:2020dzs,
    author = "Bhoonah, Amit and Bramante, Joseph and Schon, Sarah and Song, Ningqiang",
    title = "{Detecting composite dark matter with long-range and contact interactions in gas clouds}",
    eprint = "2010.07240",
    archivePrefix = "arXiv",
    primaryClass = "hep-ph",
    doi = "10.1103/PhysRevD.103.123026",
    journal = "Phys. Rev. D",
    volume = "103",
    number = "12",
    pages = "123026",
    year = "2021"
}

@article{Kavanagh:2017cru,
    author = "Kavanagh, Bradley J.",
    title = "{Earth scattering of superheavy dark matter: Updated constraints from detectors old and new}",
    eprint = "1712.04901",
    archivePrefix = "arXiv",
    primaryClass = "hep-ph",
    doi = "10.1103/PhysRevD.97.123013",
    journal = "Phys. Rev. D",
    volume = "97",
    number = "12",
    pages = "123013",
    year = "2018"
}

@article{Albuquerque:2003ei,
    author = "Albuquerque, Ivone F. M. and Baudis, Laura",
    title = "{Direct detection constraints on superheavy dark matter}",
    eprint = "astro-ph/0301188",
    archivePrefix = "arXiv",
    doi = "10.1103/PhysRevLett.90.221301",
    journal = "Phys. Rev. Lett.",
    volume = "90",
    pages = "221301",
    year = "2003",
    note = "[Erratum: Phys.Rev.Lett. 91, 229903 (2003)]"
}

@article{PhysRevLett.91.229903,
  title = {Erratum: Direct Detection Constraints on Superheavy Dark Matter [Phys. Rev. Lett. 90, 221301 (2003)]},
  author = {Albuquerque, Ivone F. M. and Baudis, Laura},
  journal = {Phys. Rev. Lett.},
  volume = {91},
  issue = {22},
  pages = {229903},
  numpages = {1},
  year = {2003},
  month = {Nov},
  publisher = {American Physical Society},
  doi = {10.1103/PhysRevLett.91.229903},
  url = {https://link.aps.org/doi/10.1103/PhysRevLett.91.229903}
}

@article{Cappiello:2020lbk,
    author = "Cappiello, Christopher V. and Collar, J. I. and Beacom, John F.",
    title = "{New experimental constraints in a new landscape for composite dark matter}",
    eprint = "2008.10646",
    archivePrefix = "arXiv",
    primaryClass = "hep-ex",
    doi = "10.1103/PhysRevD.103.023019",
    journal = "Phys. Rev. D",
    volume = "103",
    number = "2",
    pages = "023019",
    year = "2021"
}

@article{Acevedo:2021tbl,
    author = "Acevedo, Javier F. and Bramante, Joseph and Goodman, Alan",
    title = "{Old rocks, new limits: excavated ancient mica searches for dark matter}",
    eprint = "2105.06473",
    archivePrefix = "arXiv",
    primaryClass = "hep-ph",
    doi = "10.1088/1475-7516/2023/11/085",
    journal = "JCAP",
    volume = "11",
    pages = "085",
    year = "2023"
}

@article{Clark:2020mna,
    author = "Clark, Michael and Depoian, Amanda and Elshimy, Bahaa and Kopec, Abigail and Lang, Rafael F. and Li, Shengchao and Qin, Juehang",
    title = "{Direct Detection Limits on Heavy Dark Matter}",
    eprint = "2009.07909",
    archivePrefix = "arXiv",
    primaryClass = "hep-ph",
    doi = "10.1103/PhysRevD.102.123026",
    journal = "Phys. Rev. D",
    volume = "102",
    number = "12",
    pages = "123026",
    year = "2020"
}

@article{Albuquerque:2010bt,
    author = "Albuquerque, Ivone F. M. and Perez de los Heros, Carlos",
    title = "{Closing the Window on Strongly Interacting Dark Matter with IceCube}",
    eprint = "1001.1381",
    archivePrefix = "arXiv",
    primaryClass = "astro-ph.HE",
    reportNumber = "FERMILAB-PUB-09-624-A",
    doi = "10.1103/PhysRevD.81.063510",
    journal = "Phys. Rev. D",
    volume = "81",
    pages = "063510",
    year = "2010"
}

@article{Erickcek:2007jv,
    author = "Erickcek, Adrienne L. and Steinhardt, Paul J. and McCammon, Dan and McGuire, Patrick C.",
    title = "{Constraints on the Interactions between Dark Matter and Baryons from the X-ray Quantum Calorimetry Experiment}",
    eprint = "0704.0794",
    archivePrefix = "arXiv",
    primaryClass = "astro-ph",
    doi = "10.1103/PhysRevD.76.042007",
    journal = "Phys. Rev. D",
    volume = "76",
    pages = "042007",
    year = "2007"
}

@article{Gluscevic:2017ywp,
    author = "Gluscevic, Vera and Boddy, Kimberly K.",
    title = "{Constraints on Scattering of keV{\textendash}TeV Dark Matter with Protons in the Early Universe}",
    eprint = "1712.07133",
    archivePrefix = "arXiv",
    primaryClass = "astro-ph.CO",
    doi = "10.1103/PhysRevLett.121.081301",
    journal = "Phys. Rev. Lett.",
    volume = "121",
    number = "8",
    pages = "081301",
    year = "2018"
}

@article{press1985capture,
  title={Capture by the sun of a galactic population of weakly interacting, massive particles},
  author={Press, William H and Spergel, David N},
  journal={Astrophysical Journal, Part 1 (ISSN 0004-637X), vol. 296, Sept. 15, 1985, p. 679-684.},
  volume={296},
  pages={679--684},
  year={1985}
}

@article{Bottino:2002pd,
    author = "Bottino, A. and Fiorentini, G. and Fornengo, N. and Ricci, B. and Scopel, S. and Villante, F. L.",
    title = "{Does solar physics provide constraints to weakly interacting massive particles?}",
    eprint = "hep-ph/0206211",
    archivePrefix = "arXiv",
    reportNumber = "DFTT-17-2002, INFNFE-06-02",
    doi = "10.1103/PhysRevD.66.053005",
    journal = "Phys. Rev. D",
    volume = "66",
    pages = "053005",
    year = "2002"
}

@article{Bramante:2017xlb,
    author = "Bramante, Joseph and Delgado, Antonio and Martin, Adam",
    title = "{Multiscatter stellar capture of dark matter}",
    eprint = "1703.04043",
    archivePrefix = "arXiv",
    primaryClass = "hep-ph",
    doi = "10.1103/PhysRevD.96.063002",
    journal = "Phys. Rev. D",
    volume = "96",
    number = "6",
    pages = "063002",
    year = "2017"
}

@article{Graham:2018efk,
    author = "Graham, Peter W. and Janish, Ryan and Narayan, Vijay and Rajendran, Surjeet and Riggins, Paul",
    title = "{White Dwarfs as Dark Matter Detectors}",
    eprint = "1805.07381",
    archivePrefix = "arXiv",
    primaryClass = "hep-ph",
    doi = "10.1103/PhysRevD.98.115027",
    journal = "Phys. Rev. D",
    volume = "98",
    number = "11",
    pages = "115027",
    year = "2018"
}

@article{Janish:2019nkk,
    author = "Janish, Ryan and Narayan, Vijay and Riggins, Paul",
    title = "{Type Ia supernovae from dark matter core collapse}",
    eprint = "1905.00395",
    archivePrefix = "arXiv",
    primaryClass = "hep-ph",
    doi = "10.1103/PhysRevD.100.035008",
    journal = "Phys. Rev. D",
    volume = "100",
    number = "3",
    pages = "035008",
    year = "2019"
}

@article{Acevedo:2019gre,
    author = "Acevedo, Javier F. and Bramante, Joseph",
    title = "{Supernovae Sparked By Dark Matter in White Dwarfs}",
    eprint = "1904.11993",
    archivePrefix = "arXiv",
    primaryClass = "hep-ph",
    doi = "10.1103/PhysRevD.100.043020",
    journal = "Phys. Rev. D",
    volume = "100",
    number = "4",
    pages = "043020",
    year = "2019"
}

@article{Ilie:2020nzp,
    author = "Ilie, Cosmin and Levy, Caleb and Pilawa, Jacob and Zhang, Saiyang",
    title = "{Constraining dark matter properties with the first generation of stars}",
    eprint = "2009.11474",
    archivePrefix = "arXiv",
    primaryClass = "astro-ph.CO",
    doi = "10.1103/PhysRevD.104.123031",
    journal = "Phys. Rev. D",
    volume = "104",
    number = "12",
    pages = "123031",
    year = "2021"
}

@article{Acevedo:2020gro,
    author = "Acevedo, Javier F. and Bramante, Joseph and Goodman, Alan and Kopp, Joachim and Opferkuch, Toby",
    title = "{Dark Matter, Destroyer of Worlds: Neutrino, Thermal, and Existential Signatures from Black Holes in the Sun and Earth}",
    eprint = "2012.09176",
    archivePrefix = "arXiv",
    primaryClass = "hep-ph",
    reportNumber = "CERN-TH-2020-209, MITP/20-081",
    doi = "10.1088/1475-7516/2021/04/026",
    journal = "JCAP",
    volume = "04",
    pages = "026",
    year = "2021"
}

@article{Ellis:2021ztw,
    author = "Ellis, Sebastian A. R.",
    title = "{Premature black hole death of Population III stars by dark matter}",
    eprint = "2111.02414",
    archivePrefix = "arXiv",
    primaryClass = "astro-ph.CO",
    doi = "10.1088/1475-7516/2022/05/025",
    journal = "JCAP",
    volume = "05",
    number = "05",
    pages = "025",
    year = "2022"
}

@article{Anzuini:2021lnv,
    author = "Anzuini, Filippo and Bell, Nicole F. and Busoni, Giorgio and Motta, Theo F. and Robles, Sandra and Thomas, Anthony W. and Virgato, Michael",
    title = "{Improved treatment of dark matter capture in neutron stars III: nucleon and exotic targets}",
    eprint = "2108.02525",
    archivePrefix = "arXiv",
    primaryClass = "hep-ph",
    reportNumber = "ADP-21-11/T1158",
    doi = "10.1088/1475-7516/2021/11/056",
    journal = "JCAP",
    volume = "11",
    pages = "056",
    year = "2021",
    note = "[Erratum: JCAP 04, E02 (2024)]"
}

@article{Steigerwald:2022pjo,
    author = "Steigerwald, Heinrich and Marra, Valerio and Profumo, Stefano",
    title = "{Revisiting constraints on asymmetric dark matter from collapse in white dwarf stars}",
    eprint = "2203.09054",
    archivePrefix = "arXiv",
    primaryClass = "astro-ph.CO",
    doi = "10.1103/PhysRevD.105.083507",
    journal = "Phys. Rev. D",
    volume = "105",
    number = "8",
    pages = "083507",
    year = "2022"
}

@article{Ganguly:2025ffb,
    author = "Ganguly, Sougata and He, Minxi and Shin, Chang Sub and Straniero, Oscar and Yun, Seokhoon",
    title = "{Probing heavy dark matter in red giants}",
    eprint = "2509.03388",
    archivePrefix = "arXiv",
    primaryClass = "hep-ph",
    doi = "10.1103/x43m-y414",
    journal = "Phys. Rev. D",
    volume = "113",
    number = "7",
    pages = "075038",
    year = "2026"
}

@article{LHAASO:2021gok,
    author = "{LHAASO Collaboration}",
    title = "{Ultrahigh-energy photons up to 1.4 petaelectronvolts from 12 $\gamma$-ray sources}",
    journal = "Nature",
    volume = "594",
    pages = "33--36",
    year = "2021",
    doi = "10.1038/s41586-021-03498-z"
}

@book{CTAConsortium:2017dvg,
    author = "Acharya, B. S. and others",
    collaboration = "CTA Consortium",
    title = "{Science with the Cherenkov Telescope Array}",
    eprint = "1709.07997",
    archivePrefix = "arXiv",
    primaryClass = "astro-ph.IM",
    doi = "10.1142/10986",
    isbn = "978-981-327-008-4",
    publisher = "WSP",
    month = "11",
    year = "2018"
}

@article{PierreAuger:2022aty,
    author = "Abreu, P. and others",
    collaboration = "Pierre Auger",
    title = "{Search for Photons above 10$^{19}$ eV with the Surface Detector of the Pierre Auger Observatory}",
    eprint = "2209.05926",
    archivePrefix = "arXiv",
    primaryClass = "astro-ph.HE",
    reportNumber = "FERMILAB-PUB-22-722-ND-PPD-TD",
    doi = "10.1088/1475-7516/2023/05/021",
    journal = "JCAP",
    volume = "05",
    pages = "021",
    year = "2023"
}

@article{Savina:2021cva,
    author = "Savina, Pierpaolo",
    collaboration = "Pierre Auger",
    title = "{A search for ultra-high-energy photons at the Pierre Auger Observatory exploiting air-shower universality}",
    doi = "10.22323/1.395.0373",
    journal = "PoS",
    volume = "ICRC2021",
    pages = "373",
    year = "2021"
}

@article{Rautenberg:2021vvt,
    author = "Rautenberg, Julian",
    collaboration = "Pierre Auger",
    title = "{Limits on ultra-high energy photons with the Pierre Auger Observatory}",
    doi = "10.22323/1.358.0398",
    journal = "PoS",
    volume = "ICRC2019",
    pages = "398",
    year = "2021"
}

@article{TelescopeArray:2018rbt,
    author = "Abbasi, R. U. and others",
    collaboration = "Telescope Array",
    title = "{Constraints on the diffuse photon flux with energies above $10^{18}$ eV using the surface detector of the Telescope Array experiment}",
    eprint = "1811.03920",
    archivePrefix = "arXiv",
    primaryClass = "astro-ph.HE",
    reportNumber = "INR-TH-2018-026",
    doi = "10.1016/j.astropartphys.2019.03.003",
    journal = "Astropart. Phys.",
    volume = "110",
    pages = "8--14",
    year = "2019"
}

@article{TelescopeArray:2013yze,
    author = "Abu-Zayyad, T. and others",
    collaboration = "Telescope Array",
    title = "{Upper limit on the flux of photons with energies above $10^{19}$  eV using the Telescope Array surface detector}",
    eprint = "1304.5614",
    archivePrefix = "arXiv",
    primaryClass = "astro-ph.HE",
    doi = "10.1103/PhysRevD.88.112005",
    journal = "Phys. Rev. D",
    volume = "88",
    number = "11",
    pages = "112005",
    year = "2013"
}

@article{KASCADEGrande:2017vwf,
    author = "Apel, W. D. and others",
    collaboration = "KASCADE Grande",
    title = "{KASCADE-Grande Limits on the Isotropic Diffuse Gamma-Ray Flux between 100 TeV and 1 EeV}",
    eprint = "1710.02889",
    archivePrefix = "arXiv",
    primaryClass = "astro-ph.HE",
    doi = "10.3847/1538-4357/aa8bb7",
    journal = "Astrophys. J.",
    volume = "848",
    number = "1",
    pages = "1",
    year = "2017"
}

@article{Fomin:2013mia,
    author = "Fomin, Yu. A. and Kalmykov, N. N. and Kulikov, G. V. and Sulakov, V. P. and Troitsky, S. V.",
    title = "{Estimate of the fraction of primary photons in the cosmic-ray flux at energies {\textasciitilde}10{\textasciicircum}17 eV from the EAS-MSU experiment data}",
    eprint = "1307.4988",
    archivePrefix = "arXiv",
    primaryClass = "astro-ph.HE",
    doi = "10.1134/S1063776113140112",
    journal = "J. Exp. Theor. Phys.",
    volume = "117",
    pages = "1011--1023",
    year = "2013"
}

@article{Fomin:2014ura,
    author = "Fomin, Yu. A. and Kalmykov, N. N. and Kulikov, G. V. and Sulakov, V. P. and Troitsky, S. V.",
    title = "{Estimates of the cosmic gamma-ray flux at PeV to EeV energies from the EAS-MSU experiment data}",
    eprint = "1410.2599",
    archivePrefix = "arXiv",
    primaryClass = "astro-ph.HE",
    reportNumber = "INR-TH-2014-022",
    doi = "10.1134/S0021364014230040",
    journal = "Pisma Zh. Eksp. Teor. Fiz.",
    volume = "100",
    number = "11",
    pages = "797--800",
    year = "2014"
}

@article{Fomin:2017ypo,
    author = "Fomin, Yu. A. and Kalmykov, N. N. and Karpikov, I. S. and Kulikov, G. V. and Kuznetsov, M. Yu and Rubtsov, G. I. and Sulakov, V. P. and Troitsky, S. V.",
    title = "{Constraints on the flux of $\sim (10^{16} - 10^{17.5})$ eV cosmic photons from the EAS-MSU muon data}",
    eprint = "1702.08024",
    archivePrefix = "arXiv",
    primaryClass = "astro-ph.HE",
    reportNumber = "INR-TH-2017-005",
    doi = "10.1103/PhysRevD.95.123011",
    journal = "Phys. Rev. D",
    volume = "95",
    number = "12",
    pages = "123011",
    year = "2017"
}

@article{EAS-TOP:1996nfx,
    author = "Aglietta, M. and others",
    collaboration = "EAS-TOP",
    title = "{A Limit to the rate of ultrahigh-energy gamma-rays in the primary cosmic radiation}",
    reportNumber = "INFN-AE-96-21",
    doi = "10.1016/S0927-6505(96)00045-X",
    journal = "Astropart. Phys.",
    volume = "6",
    pages = "71--76",
    year = "1996"
}

@article{CASA-MIA:1997tns,
    author = "Chantell, M. C. and others",
    collaboration = "CASA-MIA",
    title = "{Limits on the isotropic diffuse flux of ultrahigh-energy gamma radiation}",
    eprint = "astro-ph/9705246",
    archivePrefix = "arXiv",
    reportNumber = "EFI-97-15",
    doi = "10.1103/PhysRevLett.79.1805",
    journal = "Phys. Rev. Lett.",
    volume = "79",
    pages = "1805--1808",
    year = "1997"
}

@inproceedings{Schatz:2003aw,
    author = "Schatz, G. and others",
    title = "{Search for extremely high energy gamma rays with the KASCADE experiment}",
    booktitle = "{28th International Cosmic Ray Conference}",
    reportNumber = "FZKA-6890I",
    pages = "2293--2296",
    month = "9",
    year = "2003"
}

@article{1992ApJ...396..649T,
       author = {{Timmes}, F.~X. and {Woosley}, S.~E.},
        title = "{The Conductive Propagation of Nuclear Flames. I. Degenerate C + O and O + NE + MG White Dwarfs}",
      journal = {\apj},
         year = 1992,
        month = sep,
       volume = {396},
        pages = {649},
          doi = {10.1086/171746},
       adsurl = {https://ui.adsabs.harvard.edu/abs/1992ApJ...396..649T}
}

@article{PhysRevLett.71.2524,
  title = {New limit on the rate-density of evaporating black holes},
  author = {Alexandreas, D. E. and Allen, G. E. and Berley, D. and Biller, S. and Burman, R. L. and Cavalli-Sforza, M. and Chang, C. Y. and Chen, M. L. and Chumney, P. and Coyne, D. and Dion, C. and Dion, G. M. and Dorfan, D. and Ellsworth, R. W. and Goodman, J. A. and Haines, T. J. and Harmon, M. and Hoffman, C. M. and Kelley, L. and Klein, S. and Nagle, D. E. and Schmidt, D. M. and Schnee, R. and Sinnis, C. and Shoup, A. and Stark, M. J. and Weeks, D. D. and Williams, D. A. and Wu, J. P. and Yang, T. and Yodh, G. B. and Zhang, W. P.},
  journal = {Phys. Rev. Lett.},
  volume = {71},
  issue = {16},
  pages = {2524--2527},
  numpages = {0},
  year = {1993},
  month = {Oct},
  publisher = {American Physical Society},
  doi = {10.1103/PhysRevLett.71.2524},
  url = {https://link.aps.org/doi/10.1103/PhysRevLett.71.2524}
}

@article{Linton:2006yu,
    author = "Linton, E. T. and others",
    title = "{A new search for primordial black hole evaporations using the Whipple gamma-ray telescope}",
    doi = "10.1088/1475-7516/2006/01/013",
    journal = "JCAP",
    volume = "01",
    pages = "013",
    year = "2006"
}

@article{Abdo:2014apa,
    author = "Abdo, A. A. and others",
    title = "{Milagro Limits and HAWC Sensitivity for the Rate-Density of Evaporating Primordial Black Holes}",
    eprint = "1407.1686",
    archivePrefix = "arXiv",
    primaryClass = "astro-ph.HE",
    doi = "10.1016/j.astropartphys.2014.10.007",
    journal = "Astropart. Phys.",
    volume = "64",
    pages = "4--12",
    year = "2015"
}

@inproceedings{Glicenstein:2013vha,
    author = "Glicenstein, J-F. and Barnacka, A. and Vivier, M. and Herr, T.",
    collaboration = "H.E.S.S.",
    title = "{Limits on Primordial Black Hole evaporation with the H.E.S.S. array of Cherenkov telescopes}",
    booktitle = "{33rd International Cosmic Ray Conference}",
    eprint = "1307.4898",
    archivePrefix = "arXiv",
    primaryClass = "astro-ph.HE",
    pages = "0930",
    month = "7",
    year = "2013"
}

@article{HESS:2023zzd,
    author = "Aharonian, F. and others",
    collaboration = "H.E.S.S.",
    title = "{Search for the evaporation of primordial black holes with H.E.S.S.}",
    eprint = "2303.12855",
    archivePrefix = "arXiv",
    primaryClass = "astro-ph.HE",
    doi = "10.1088/1475-7516/2023/04/040",
    journal = "JCAP",
    volume = "04",
    pages = "040",
    year = "2023"
}

@article{Archambault:2017asc,
    author = "Archambault, Simon",
    collaboration = "VERITAS",
    title = "{Search for Primordial Black Hole Evaporation with VERITAS}",
    eprint = "1709.00307",
    archivePrefix = "arXiv",
    primaryClass = "astro-ph.HE",
    doi = "10.22323/1.301.0691",
    journal = "PoS",
    volume = "ICRC2017",
    pages = "691",
    year = "2018"
}

@article{HAWC:2019wla,
    author = "Albert, A. and others",
    collaboration = "HAWC",
    title = "{Constraining the Local Burst Rate Density of Primordial Black Holes with HAWC}",
    eprint = "1911.04356",
    archivePrefix = "arXiv",
    primaryClass = "astro-ph.HE",
    doi = "10.1088/1475-7516/2020/04/026",
    journal = "JCAP",
    volume = "04",
    pages = "026",
    year = "2020"
}

@article{LHAASO:2025kyn,
    author = "Cao, Zhen and others",
    collaboration = "LHAASO",
    title = "{All-Sky Search for Individual Primordial Black Hole Bursts with LHAASO}",
    eprint = "2505.24586",
    archivePrefix = "arXiv",
    primaryClass = "astro-ph.HE",
    doi = "10.1103/nkby-9cs3",
    journal = "Phys. Rev. Lett.",
    volume = "135",
    number = "18",
    pages = "181005",
    year = "2025"
}

@INPROCEEDINGS{1995ICRC....2..112A,
       author = {{Amenomori}, M. and {Cao}, Z. and {Dai}, B.~Z. and {Ding}, L.~K. and {Feng}, Y.~X. and {Feng}, Z.~Y. and {Hibino}, K. and {Hotta}, N. and {Huang}, Q. and {Huo}, A.~X. and et al.},
        title = "{Search for 10 TeV Gamma Bursts from Evaporating Primordial Black Holes with the Tibet Air Shower Array}",
    booktitle = {International Cosmic Ray Conference},
         year = 1995,
       series = {International Cosmic Ray Conference},
       volume = {2},
        month = jan,
        pages = {112},
       adsurl = {https://scixplorer.org/abs/1995ICRC....2..112A}
}

@article{HESS:2016pst,
    author = "Abramowski, A. and others",
    collaboration = "H.E.S.S.",
    title = "{Acceleration of petaelectronvolt protons in the Galactic Centre}",
    eprint = "1603.07730",
    archivePrefix = "arXiv",
    primaryClass = "astro-ph.HE",
    doi = "10.1038/nature17147",
    journal = "Nature",
    volume = "531",
    pages = "476",
    year = "2016"
}

@article{Albert:2024aaa,
    author = "Albert, A. and others",
    title = "{Observation of the Galactic Center PeVatron beyond 100 TeV with HAWC}",
    eprint = "2407.03682",
    archivePrefix = "arXiv",
    primaryClass = "astro-ph.HE",
    doi = "10.3847/2041-8213/ad772e",
    journal = "Astrophys. J. Lett.",
    volume = "973",
    number = "1",
    pages = "L34",
    year = "2024"
}

@article{SWGO:2025taj,
    author = "Abreu, P. and others",
    collaboration = "SWGO",
    title = "{Science prospects for the Southern Wide-field Gamma-ray Observatory: SWGO}",
    eprint = "2506.01786",
    archivePrefix = "arXiv",
    primaryClass = "astro-ph.HE",
    doi = "10.1016/j.astropartphys.2026.103313",
    journal = "Astropart. Phys.",
    volume = "185",
    pages = "103313",
    year = "2027"
}

@article{Goldman:1989nd,
    author = "Goldman, I. and Nussinov, S.",
    title = "{Weakly Interacting Massive Particles and Neutron Stars}",
    doi = "10.1103/PhysRevD.40.3221",
    journal = "Phys. Rev. D",
    volume = "40",
    pages = "3221--3230",
    year = "1989"
}

@article{Kouvaris:2010vv,
    author = "Kouvaris, Chris and Tinyakov, Peter",
    title = "{Can Neutron stars constrain Dark Matter?}",
    eprint = "1004.0586",
    archivePrefix = "arXiv",
    primaryClass = "astro-ph.GA",
    doi = "10.1103/PhysRevD.82.063531",
    journal = "Phys. Rev. D",
    volume = "82",
    pages = "063531",
    year = "2010"
}

@article{McDermott:2011jp,
    author = "McDermott, Samuel D. and Yu, Hai-Bo and Zurek, Kathryn M.",
    title = "{Constraints on Scalar Asymmetric Dark Matter from Black Hole Formation in Neutron Stars}",
    eprint = "1103.5472",
    archivePrefix = "arXiv",
    primaryClass = "hep-ph",
    reportNumber = "MCTP-11-16",
    doi = "10.1103/PhysRevD.85.023519",
    journal = "Phys. Rev. D",
    volume = "85",
    pages = "023519",
    year = "2012"
}

@article{Baryakhtar:2017dbj,
    author = "Baryakhtar, Masha and Bramante, Joseph and Li, Shirley Weishi and Linden, Tim and Raj, Nirmal",
    title = "{Dark Kinetic Heating of Neutron Stars and An Infrared Window On WIMPs, SIMPs, and Pure Higgsinos}",
    eprint = "1704.01577",
    archivePrefix = "arXiv",
    primaryClass = "hep-ph",
    doi = "10.1103/PhysRevLett.119.131801",
    journal = "Phys. Rev. Lett.",
    volume = "119",
    number = "13",
    pages = "131801",
    year = "2017"
}

@article{Kouvaris:2007ay,
    author = "Kouvaris, Chris",
    title = "{WIMP Annihilation and Cooling of Neutron Stars}",
    eprint = "0708.2362",
    archivePrefix = "arXiv",
    primaryClass = "astro-ph",
    doi = "10.1103/PhysRevD.77.023006",
    journal = "Phys. Rev. D",
    volume = "77",
    pages = "023006",
    year = "2008"
}

@article{Raj:2017wrv,
    author = "Raj, Nirmal and Tanedo, Philip and Yu, Hai-Bo",
    title = "{Neutron stars at the dark matter direct detection frontier}",
    eprint = "1707.09442",
    archivePrefix = "arXiv",
    primaryClass = "hep-ph",
    reportNumber = "UCR-TR-2017-FLIP-NCC-1701",
    doi = "10.1103/PhysRevD.97.043006",
    journal = "Phys. Rev. D",
    volume = "97",
    number = "4",
    pages = "043006",
    year = "2018"
}

@article{Graham:2015apa,
    author = "Graham, Peter W. and Rajendran, Surjeet and Varela, Jaime",
    title = "{Dark Matter Triggers of Supernovae}",
    eprint = "1505.04444",
    archivePrefix = "arXiv",
    primaryClass = "hep-ph",
    doi = "10.1103/PhysRevD.92.063007",
    journal = "Phys. Rev. D",
    volume = "92",
    number = "6",
    pages = "063007",
    year = "2015"
}

@article{Ebadi:2024oaq,
    author = "Ebadi, Reza and Strokov, Vladimir and Tanin, Erwin H. and Berti, Emanuele and Walsworth, Ronald L.",
    title = "{LISA double white dwarf binaries as Galactic accelerometers}",
    eprint = "2405.13109",
    archivePrefix = "arXiv",
    primaryClass = "gr-qc",
    doi = "10.1103/PhysRevD.111.044023",
    journal = "Phys. Rev. D",
    volume = "111",
    number = "4",
    pages = "044023",
    year = "2025"
}

@article{Ebadi:2025umm,
    author = "Ebadi, Reza and Tanin, Erwin H.",
    title = "{Gravothermal pileup of collisional dark matter around compact objects}",
    eprint = "2507.11601",
    archivePrefix = "arXiv",
    primaryClass = "hep-ph",
    doi = "10.1103/qspg-rgh1",
    journal = "Phys. Rev. D",
    volume = "113",
    number = "5",
    pages = "055012",
    year = "2026"
}

@article{Garani:2018kkd,
    author = "Garani, Raghuveer and Genolini, Yoann and Hambye, Thomas",
    title = "{New Analysis of Neutron Star Constraints on Asymmetric Dark Matter}",
    eprint = "1812.08773",
    archivePrefix = "arXiv",
    primaryClass = "hep-ph",
    reportNumber = "ULB-TH/18-16",
    doi = "10.1088/1475-7516/2019/05/035",
    journal = "JCAP",
    volume = "05",
    pages = "035",
    year = "2019"
}

@article{Bell:2013xk,
    author = "Bell, Nicole F. and Melatos, Andrew and Petraki, Kalliopi",
    title = "{Realistic neutron star constraints on bosonic asymmetric dark matter}",
    eprint = "1301.6811",
    archivePrefix = "arXiv",
    primaryClass = "hep-ph",
    reportNumber = "NIKHEF-2013-002",
    doi = "10.1103/PhysRevD.87.123507",
    journal = "Phys. Rev. D",
    volume = "87",
    number = "12",
    pages = "123507",
    year = "2013"
}

@article{Leane:2017vag,
    author = "Leane, Rebecca K. and Ng, Kenny C. Y. and Beacom, John F.",
    title = "{Powerful Solar Signatures of Long-Lived Dark Mediators}",
    eprint = "1703.04629",
    archivePrefix = "arXiv",
    primaryClass = "astro-ph.HE",
    doi = "10.1103/PhysRevD.95.123016",
    journal = "Phys. Rev. D",
    volume = "95",
    number = "12",
    pages = "123016",
    year = "2017"
}

@article{Batell:2009zp,
    author = "Batell, Brian and Pospelov, Maxim and Ritz, Adam and Shang, Yanwen",
    title = "{Solar Gamma Rays Powered by Secluded Dark Matter}",
    eprint = "0910.1567",
    archivePrefix = "arXiv",
    primaryClass = "hep-ph",
    doi = "10.1103/PhysRevD.81.075004",
    journal = "Phys. Rev. D",
    volume = "81",
    pages = "075004",
    year = "2010"
}

@article{Leane:2021ihh,
    author = "Leane, Rebecca K. and Linden, Tim and Mukhopadhyay, Payel and Toro, Natalia",
    title = "{Celestial-Body Focused Dark Matter Annihilation Throughout the Galaxy}",
    eprint = "2101.12213",
    archivePrefix = "arXiv",
    primaryClass = "astro-ph.HE",
    doi = "10.1103/PhysRevD.103.075030",
    journal = "Phys. Rev. D",
    volume = "103",
    number = "7",
    pages = "075030",
    year = "2021"
}

@article{Bertoni:2013bsa,
    author = "Bertoni, Bridget and Nelson, Ann E. and Reddy, Sanjay",
    title = "{Dark Matter Thermalization in Neutron Stars}",
    eprint = "1309.1721",
    archivePrefix = "arXiv",
    primaryClass = "hep-ph",
    reportNumber = "INT-PUB-13-038",
    doi = "10.1103/PhysRevD.88.123505",
    journal = "Phys. Rev. D",
    volume = "88",
    pages = "123505",
    year = "2013"
}

@article{Yakovlev:1999sk,
    author = "Yakovlev, D. G. and Levenfish, K. P. and Shibanov, Yu. A.",
    title = "{Cooling neutron stars and superfluidity in their interiors}",
    eprint = "astro-ph/9906456",
    archivePrefix = "arXiv",
    doi = "10.1070/PU1999v042n08ABEH000556",
    journal = "Phys. Usp.",
    volume = "42",
    pages = "737--778",
    year = "1999"
}

@article{Sedrakian:2018ydt,
    author = "Sedrakian, Armen and Clark, John W.",
    title = "{Superfluidity in nuclear systems and neutron stars}",
    eprint = "1802.00017",
    archivePrefix = "arXiv",
    primaryClass = "nucl-th",
    doi = "10.1140/epja/i2019-12863-6",
    journal = "Eur. Phys. J. A",
    volume = "55",
    number = "9",
    pages = "167",
    year = "2019"
}

@article{Bell:2020jou,
    author = "Bell, Nicole F. and Busoni, Giorgio and Robles, Sandra and Virgato, Michael",
    title = "{Improved Treatment of Dark Matter Capture in Neutron Stars}",
    eprint = "2004.14888",
    archivePrefix = "arXiv",
    primaryClass = "hep-ph",
    doi = "10.1088/1475-7516/2020/09/028",
    journal = "JCAP",
    volume = "09",
    pages = "028",
    year = "2020"
}

@article{Bell:2021fye,
    author = "Bell, Nicole F. and Busoni, Giorgio and Ramirez-Quezada, Maura E. and Robles, Sandra and Virgato, Michael",
    title = "{Improved treatment of dark matter capture in white dwarfs}",
    eprint = "2104.14367",
    archivePrefix = "arXiv",
    primaryClass = "hep-ph",
    reportNumber = "IPPP/20/54",
    doi = "10.1088/1475-7516/2021/10/083",
    journal = "JCAP",
    volume = "10",
    pages = "083",
    year = "2021"
}

@article{Dasgupta:2019juq,
    author = "Dasgupta, Basudeb and Gupta, Aritra and Ray, Anupam",
    title = "{Dark matter capture in celestial objects: Improved treatment of multiple scattering and updated constraints from white dwarfs}",
    eprint = "1906.04204",
    archivePrefix = "arXiv",
    primaryClass = "hep-ph",
    reportNumber = "TIFR/TH/19-20",
    doi = "10.1088/1475-7516/2019/08/018",
    journal = "JCAP",
    volume = "08",
    pages = "018",
    year = "2019"
}

@article{Simon:2010ek,
    author = "Simon, Joshua D. and others",
    title = "{A Complete Spectroscopic Survey of the Milky Way Satellite Segue 1: The Darkest Galaxy}",
    eprint = "1007.4198",
    archivePrefix = "arXiv",
    primaryClass = "astro-ph.GA",
    doi = "10.1088/0004-637X/733/1/46",
    journal = "Astrophys. J.",
    volume = "733",
    pages = "46",
    year = "2011"
}

@article{Chung:1998zb,
    author = "Chung, Daniel J. H. and Kolb, Edward W. and Riotto, Antonio",
    title = "{Superheavy dark matter}",
    eprint = "hep-ph/9802238",
    archivePrefix = "arXiv",
    reportNumber = "FERMILAB-PUB-98-021-A, CERN-TH-98-37, OUTP-98-02-P, FERMILAB-FERMILAB-PUB-98-021-A, CERN-CERN-TH-98-37, OXFORD-U. --OUTP-98-02-P",
    doi = "10.1103/PhysRevD.59.023501",
    journal = "Phys. Rev. D",
    volume = "59",
    pages = "023501",
    year = "1998"
}

@article{Kolb:2023ydq,
    author = "Kolb, Edward W. and Long, Andrew J.",
    title = "{Cosmological gravitational particle production and its implications for cosmological relics}",
    eprint = "2312.09042",
    archivePrefix = "arXiv",
    primaryClass = "astro-ph.CO",
    doi = "10.1103/RevModPhys.96.045005",
    journal = "Rev. Mod. Phys.",
    volume = "96",
    number = "4",
    pages = "045005",
    year = "2024"
}

@article{Bernal:2017kxu,
    author = "Bernal, Nicol{\'a}s and Heikinheimo, Matti and Tenkanen, Tommi and Tuominen, Kimmo and Vaskonen, Ville",
    title = "{The Dawn of FIMP Dark Matter: A Review of Models and Constraints}",
    eprint = "1706.07442",
    archivePrefix = "arXiv",
    primaryClass = "hep-ph",
    reportNumber = "PI-UAN-2017-602FT, HIP-2017-08-TH, PI-UAN--2017--602FT, HIP--2017--08-TH",
    doi = "10.1142/S0217751X1730023X",
    journal = "Int. J. Mod. Phys. A",
    volume = "32",
    number = "27",
    pages = "1730023",
    year = "2017"
}

@article{Hall:2009bx,
    author = "Hall, Lawrence J. and Jedamzik, Karsten and March-Russell, John and West, Stephen M.",
    title = "{Freeze-In Production of FIMP Dark Matter}",
    eprint = "0911.1120",
    archivePrefix = "arXiv",
    primaryClass = "hep-ph",
    reportNumber = "OUTP-09-18-P, UCB-PTH-09-32",
    doi = "10.1007/JHEP03(2010)080",
    journal = "JHEP",
    volume = "03",
    pages = "080",
    year = "2010"
}

@article{Griest:1989wd,
    author = "Griest, Kim and Kamionkowski, Marc",
    title = "{Unitarity Limits on the Mass and Radius of Dark Matter Particles}",
    reportNumber = "CFPA-TH-89-013, FERMILAB-PUB-89-205-A",
    doi = "10.1103/PhysRevLett.64.615",
    journal = "Phys. Rev. Lett.",
    volume = "64",
    pages = "615",
    year = "1990"
}

@article{Bell:2011sn,
    author = "Bell, Nicole F. and Petraki, Kalliopi",
    title = "{Enhanced neutrino signals from dark matter annihilation in the Sun via metastable mediators}",
    eprint = "1102.2958",
    archivePrefix = "arXiv",
    primaryClass = "hep-ph",
    doi = "10.1088/1475-7516/2011/04/003",
    journal = "JCAP",
    volume = "04",
    pages = "003",
    year = "2011"
}

@article{Elor:2015bho,
    author = "Elor, Gilly and Rodd, Nicholas L. and Slatyer, Tracy R. and Xue, Wei",
    title = "{Model-Independent Indirect Detection Constraints on Hidden Sector Dark Matter}",
    eprint = "1511.08787",
    archivePrefix = "arXiv",
    primaryClass = "hep-ph",
    reportNumber = "MIT-CTP-4742",
    doi = "10.1088/1475-7516/2016/06/024",
    journal = "JCAP",
    volume = "06",
    pages = "024",
    year = "2016"
}

@article{McMillan:2016jtx,
    author = "McMillan, Paul J.",
    title = "{The mass distribution and gravitational potential of the Milky Way}",
    eprint = "1608.00971",
    archivePrefix = "arXiv",
    primaryClass = "astro-ph.GA",
    doi = "10.1093/mnras/stw2759",
    journal = "Mon. Not. Roy. Astron. Soc.",
    volume = "465",
    number = "1",
    pages = "76--94",
    year = "2016"
}

@article{Navarro:1995iw,
    author = "Navarro, Julio F. and Frenk, Carlos S. and White, Simon D. M.",
    title = "{The Structure of cold dark matter halos}",
    eprint = "astro-ph/9508025",
    archivePrefix = "arXiv",
    doi = "10.1086/177173",
    journal = "Astrophys. J.",
    volume = "462",
    pages = "563--575",
    year = "1996"
}

@article{Reisenegger:1994be,
    author = "Reisenegger, Andreas",
    title = "{Deviations from chemical equilibrium due to spindown as an internal heat source in neutron stars}",
    eprint = "astro-ph/9410035",
    archivePrefix = "arXiv",
    reportNumber = "IASSNS-AST-94-52",
    doi = "10.1086/175480",
    journal = "Astrophys. J.",
    volume = "442",
    pages = "749",
    year = "1995"
}

@article{Potekhin:1997mn,
    author = "Potekhin, A. Y. and Chabrier, G. and Yakovlev, D. G.",
    title = "{Internal temperatures and cooling of neutron stars with accreted envelopes}",
    eprint = "astro-ph/9706148",
    archivePrefix = "arXiv",
    journal = "Astron. Astrophys.",
    volume = "323",
    pages = "415",
    year = "1997"
}

@article{Tanin:2026crp,
    author = "Tanin, Erwin H. and Wang, Yikun",
    title = "{Gradient-Produced Neutrinos}",
    eprint = "2604.21968",
    archivePrefix = "arXiv",
    primaryClass = "hep-ph",
    month = "4",
    year = "2026"
}

@article{Ebadi:2026umu,
    author = "Ebadi, Reza and Graham, Peter W. and Rajendran, Surjeet and Tanin, Erwin H. and Wong, Samuel S. Y.",
    title = "{Searching for heavy charged relics in the Earth}",
    eprint = "2607.09845",
    archivePrefix = "arXiv",
    primaryClass = "hep-ph",
    reportNumber = "FERMILAB-PUB-26-0571-SQMS-V",
    month = "7",
    year = "2026"
}

@article{Ebadi:2021cte,
    author = "Ebadi, Reza and others",
    title = "{Ultraheavy dark matter search with electron microscopy of geological quartz}",
    eprint = "2105.03998",
    archivePrefix = "arXiv",
    primaryClass = "hep-ph",
    doi = "10.1103/PhysRevD.104.015041",
    journal = "Phys. Rev. D",
    volume = "104",
    number = "1",
    pages = "015041",
    year = "2021"
}

@article{Figueroa:2018twl,
    author = "Figueroa, Daniel G. and Tanin, Erwin H.",
    title = "{Inconsistency of an inflationary sector coupled only to Einstein gravity}",
    eprint = "1811.04093",
    archivePrefix = "arXiv",
    primaryClass = "astro-ph.CO",
    doi = "10.1088/1475-7516/2019/10/050",
    journal = "JCAP",
    volume = "10",
    pages = "050",
    year = "2019"
}

@article{Figueroa:2019paj,
    author = "Figueroa, Daniel G. and Tanin, Erwin H.",
    title = "{Ability of LIGO and LISA to probe the equation of state of the early Universe}",
    eprint = "1905.11960",
    archivePrefix = "arXiv",
    primaryClass = "astro-ph.CO",
    doi = "10.1088/1475-7516/2019/08/011",
    journal = "JCAP",
    volume = "08",
    pages = "011",
    year = "2019"
}

@article{Graham:2025gtd,
    author = "Graham, Peter W. and Ramani, Harikrishnan and Simon, Olivier and Tanin, Erwin H.",
    title = "{Cosmological limits on strong dark forces}",
    eprint = "2511.09614",
    archivePrefix = "arXiv",
    primaryClass = "hep-ph",
    doi = "10.1103/pkkh-t861",
    journal = "Phys. Rev. D",
    volume = "114",
    number = "6",
    pages = "063542",
    year = "2026"
}

@article{Kaplan:2024dsn,
    author = "Kaplan, David E. and Luo, Xuheng and Nguyen, Ngan H. and Rajendran, Surjeet and Tanin, Erwin H.",
    title = "{Indirect searches for ultraheavy dark matter in the time domain}",
    eprint = "2407.06262",
    archivePrefix = "arXiv",
    primaryClass = "hep-ph",
    reportNumber = "FERMILAB-PUB-24-0484-SQMS-V",
    doi = "10.1103/PhysRevD.111.023041",
    journal = "Phys. Rev. D",
    volume = "111",
    number = "2",
    pages = "023041",
    year = "2025"
}

@article{Fedderke:2024hfy,
    author = "Fedderke, Michael A. and Kaplan, David E. and Mathur, Anubhav and Rajendran, Surjeet and Tanin, Erwin H.",
    title = "{Fireball antinucleosynthesis}",
    eprint = "2402.15581",
    archivePrefix = "arXiv",
    primaryClass = "hep-ph",
    reportNumber = "FERMILAB-PUB-24-0514-SQMS-V",
    doi = "10.1103/PhysRevD.109.123028",
    journal = "Phys. Rev. D",
    volume = "109",
    number = "12",
    pages = "123028",
    year = "2024"
}

@article{Chang:2023quo,
    author = "Chang, Jae Hyeok and Ebadi, Reza and Luo, Xuheng and Tanin, Erwin H.",
    title = "{Spectral distortions of astrophysical blackbodies as axion probes}",
    eprint = "2305.03749",
    archivePrefix = "arXiv",
    primaryClass = "hep-ph",
    reportNumber = "UMD-PP-022-05",
    doi = "10.1103/PhysRevD.108.075013",
    journal = "Phys. Rev. D",
    volume = "108",
    number = "7",
    pages = "075013",
    year = "2023"
}

@article{Page:2004fy,
    author = "Page, Dany and Lattimer, James M. and Prakash, Madappa and Steiner, Andrew W.",
    title = "{Minimal cooling of neutron stars: A New paradigm}",
    eprint = "astro-ph/0403657",
    archivePrefix = "arXiv",
    doi = "10.1086/424844",
    journal = "Astrophys. J. Suppl.",
    volume = "155",
    pages = "623--650",
    year = "2004"
}

@article{Raj:2024kjq,
    author = "Raj, Nirmal and Shivanna, Prajwal and Rachh, Gaurav Niraj",
    title = "{Exploring reheated sub-40000 Kelvin neutron stars with JWST, ELT, and TMT}",
    eprint = "2403.07496",
    archivePrefix = "arXiv",
    primaryClass = "astro-ph.HE",
    doi = "10.1103/PhysRevD.109.123040",
    journal = "Phys. Rev. D",
    volume = "109",
    number = "12",
    pages = "123040",
    year = "2024"
}

@article{Chatterjee:2022dhp,
    author = "Chatterjee, Shiuli and Garani, Raghuveer and Jain, Rajeev Kumar and Kanodia, Brijesh and Kumar, M. S. N. and Vempati, Sudhir K.",
    title = "{Faint light of old neutron stars and detectability at the James Webb Space Telescope}",
    eprint = "2205.05048",
    archivePrefix = "arXiv",
    primaryClass = "astro-ph.HE",
    doi = "10.1103/PhysRevD.108.L021301",
    journal = "Phys. Rev. D",
    volume = "108",
    number = "2",
    pages = "L021301",
    year = "2023"
}

@article{Bell:2024qmj,
    author = "Bell, Nicole F. and Busoni, Giorgio and Robles, Sandra and Virgato, Michael",
    title = "{Heavy dark matter in white dwarfs: multiple-scattering capture and thermalization}",
    eprint = "2404.16272",
    archivePrefix = "arXiv",
    primaryClass = "hep-ph",
    reportNumber = "KCL-PH-TH/2024-20, INT-PUB-24-016, FERMILAB-PUB-24-0196-T",
    doi = "10.1088/1475-7516/2024/07/051",
    journal = "JCAP",
    volume = "07",
    pages = "051",
    year = "2024"
}

@article{Bernal:2026clv,
    author = "Bernal, Nicol{\'a}s and Mukherjee, Sagnik and Unwin, James",
    title = "{Minimal freeze-in dark matter: Reviving electroweak doublet dark matter with Boltzmann suppressed freeze-in}",
    eprint = "2602.10112",
    archivePrefix = "arXiv",
    primaryClass = "hep-ph",
    doi = "10.1103/1sts-sydk",
    journal = "Phys. Rev. D",
    volume = "113",
    number = "11",
    pages = "115065",
    year = "2026"
}

@article{Akmal:1998cf,
    author = "Akmal, A. and Pandharipande, V. R. and Ravenhall, D. G.",
    title = "{The Equation of state of nucleon matter and neutron star structure}",
    eprint = "nucl-th/9804027",
    archivePrefix = "arXiv",
    doi = "10.1103/PhysRevC.58.1804",
    journal = "Phys. Rev. C",
    volume = "58",
    pages = "1804--1828",
    year = "1998"
}

@article{Kepler:2006ns,
    author = "Kepler, S. O. and Kleinman, S. J. and Nitta, A. and Koester, D. and Castanheira, B. G. and Giovannini, O. and Costa, A. F. M. and Althaus, L.",
    title = "{White Dwarf Mass Distribution in the SDSS}",
    eprint = "astro-ph/0612277",
    archivePrefix = "arXiv",
    doi = "10.1111/j.1365-2966.2006.11388.x",
    journal = "Mon. Not. Roy. Astron. Soc.",
    volume = "375",
    pages = "1315--1324",
    year = "2007"
}

@article{Guillot:2019ugf,
    author = "Guillot, Sebastien and Pavlov, G. G. and Reyes, C. and Reisenegger, A. and Rodriguez, L. and Rangelov, B. and Kargaltsev, O.",
    title = "{Hubble Space Telescope Nondetection of PSR J2144{\textendash}3933: The Coldest Known Neutron Star}",
    eprint = "1901.07998",
    archivePrefix = "arXiv",
    primaryClass = "astro-ph.HE",
    doi = "10.3847/1538-4357/ab0f38",
    journal = "Astrophys. J.",
    volume = "874",
    number = "2",
    pages = "175",
    year = "2019"
}

@article{seitenzahl2009spontaneous,
  title={Spontaneous initiation of detonations in white dwarf environments: determination of critical sizes},
  author={Seitenzahl, Ivo R and Meakin, Casey A and Townsley, Dean M and Lamb, Don Q and Truran, James W},
  journal={The Astrophysical Journal},
  volume={696},
  number={1},
  pages={515--527},
  year={2009},
  publisher={The American Astronomical Society}
}

@article{Baldo:2007jx,
    author = "Baldo, M. and Schulze, H. -J.",
    title = "{Proton pairing in neutron stars}",
    doi = "10.1103/PhysRevC.75.025802",
    journal = "Phys. Rev. C",
    volume = "75",
    pages = "025802",
    year = "2007"
}

@ARTICLE{1982ApJ...259L..19G,
       author = {{Gudmundsson}, E.~H. and {Pethick}, C.~J. and {Epstein}, R.~I.},
        title = "{Neutron star envelopes}",
      journal = {\apjl},
         year = 1982,
        month = aug,
       volume = {259},
        pages = {L19-L23},
          doi = {10.1086/183840},
       adsurl = {https://scixplorer.org/abs/1982ApJ...259L..19G}
}

@article{3096771,
    author = "Feng, Qi and Collaboration, The VERITAS and Tanin, Erwin H. and Nguyen, Ngan Hoang and Luo, Xuheng and Freeman, Rachel",
    collaboration = "VERITAS",
    title = "{Probing Ultraheavy Dark Matter with VERITAS}"
}

@article{UGRBs,
    author = "Nguyen, Ngan H. and  Tanin, Erwin H. and Luo, Xuheng and The-VERITAS-Collaboration and Freeman, Rachel",
    title = "{Ultrashort Gamma-Ray Burst Search in VERITAS Archival Data: Simulations}",
    journal = "to appear"
}

@article{Henrich:2025sli,
    author = "Henrich, Stephen E. and Mambrini, Yann and Olive, Keith A.",
    title = "{Ultrarelativistic Freeze-Out: A Bridge from WIMPs to FIMPs}",
    eprint = "2511.02117",
    archivePrefix = "arXiv",
    primaryClass = "hep-ph",
    reportNumber = "UMN-TH-4513/25, FTPI-MINN-25/15",
    doi = "10.1103/zk9k-nbpj",
    journal = "Phys. Rev. Lett.",
    volume = "135",
    number = "22",
    pages = "221002",
    year = "2025"
}

@article{Henrich:2025gsd,
    author = "Henrich, Stephen E. and Gross, Mathieu and Mambrini, Yann and Olive, Keith A.",
    title = "{Ultrarelativistic freeze-out during reheating}",
    eprint = "2505.04703",
    archivePrefix = "arXiv",
    primaryClass = "hep-ph",
    reportNumber = "UMN-TH-4422/25, FTPI-MINN-25/04",
    doi = "10.1103/6yrm-g8t2",
    journal = "Phys. Rev. D",
    volume = "112",
    number = "10",
    pages = "103538",
    year = "2025"
}

@article{Nguyen:2022zwb,
    author = "Nguyen, Thong T. Q. and Tait, Tim M. P.",
    title = "{Bounds on long-lived dark matter mediators from neutron stars}",
    eprint = "2212.12547",
    archivePrefix = "arXiv",
    primaryClass = "hep-ph",
    doi = "10.1103/PhysRevD.107.115016",
    journal = "Phys. Rev. D",
    volume = "107",
    number = "11",
    pages = "115016",
    year = "2023"
}

@article{Bose:2021yhz,
    author = "Bose, Debajit and Maity, Tarak Nath and Ray, Tirtha Sankar",
    title = "{Neutrinos from captured dark matter annihilation in a galactic population of neutron stars}",
    eprint = "2108.12420",
    archivePrefix = "arXiv",
    primaryClass = "hep-ph",
    doi = "10.1088/1475-7516/2022/05/001",
    journal = "JCAP",
    volume = "05",
    number = "05",
    pages = "001",
    year = "2022"
}

@article{Leane:2021tjj,
    author = "Leane, Rebecca K. and Linden, Tim",
    title = "{First Analysis of Jupiter in Gamma Rays and a New Search for Dark Matter}",
    eprint = "2104.02068",
    archivePrefix = "arXiv",
    primaryClass = "astro-ph.HE",
    reportNumber = "SLAC-PUB-17594",
    doi = "10.1103/PhysRevLett.131.071001",
    journal = "Phys. Rev. Lett.",
    volume = "131",
    number = "7",
    pages = "071001",
    year = "2023"
}

@article{Castellina:2019irv,
    author = "Castellina, Antonella",
    editor = "Lhenry-Yvon, I. and Biteau, J. and Biteau, O. and Ghia, P.",
    collaboration = "Pierre Auger",
    title = "{AugerPrime: the Pierre Auger Observatory Upgrade}",
    eprint = "1905.04472",
    archivePrefix = "arXiv",
    primaryClass = "astro-ph.HE",
    doi = "10.1051/epjconf/201921006002",
    journal = "EPJ Web Conf.",
    volume = "210",
    pages = "06002",
    year = "2019"
}

@article{IceCube:2016tpw,
    author = "Aartsen, M. G. and others",
    collaboration = "IceCube",
    title = "{All-sky Search for Time-integrated Neutrino Emission from Astrophysical Sources with 7 yr of IceCube Data}",
    eprint = "1609.04981",
    archivePrefix = "arXiv",
    primaryClass = "astro-ph.HE",
    doi = "10.3847/1538-4357/835/2/151",
    journal = "Astrophys. J.",
    volume = "835",
    number = "2",
    pages = "151",
    year = "2017"
}

@article{Griest:1990kh,
    author = "Griest, Kim and Seckel, David",
    title = "{Three exceptions in the calculation of relic abundances}",
    reportNumber = "CFPA-TH-90-001A, BA-90-79",
    doi = "10.1103/PhysRevD.43.3191",
    journal = "Phys. Rev. D",
    volume = "43",
    pages = "3191--3203",
    year = "1991"
}

@article{Kouvaris:2018wnh,
    author = "Kouvaris, Chris and Tinyakov, Peter and Tytgat, Michel H. G.",
    title = "{NonPrimordial Solar Mass Black Holes}",
    eprint = "1804.06740",
    archivePrefix = "arXiv",
    primaryClass = "astro-ph.HE",
    reportNumber = "ULB-TH-18-05, CP3-ORIGINS-2018-014, ULB-TH/18-05, CP3-Origins-2018-014 DNRF90",
    doi = "10.1103/PhysRevLett.121.221102",
    journal = "Phys. Rev. Lett.",
    volume = "121",
    number = "22",
    pages = "221102",
    year = "2018"
}

@article{Hochberg:2014dra,
    author = "Hochberg, Yonit and Kuflik, Eric and Volansky, Tomer and Wacker, Jay G.",
    title = "{Mechanism for Thermal Relic Dark Matter of Strongly Interacting Massive Particles}",
    eprint = "1402.5143",
    archivePrefix = "arXiv",
    primaryClass = "hep-ph",
    doi = "10.1103/PhysRevLett.113.171301",
    journal = "Phys. Rev. Lett.",
    volume = "113",
    pages = "171301",
    year = "2014"
}

@article{Petraki:2014uza,
    author = "Petraki, Kalliopi and Pearce, Lauren and Kusenko, Alexander",
    title = "{Self-interacting asymmetric dark matter coupled to a light massive dark photon}",
    eprint = "1403.1077",
    archivePrefix = "arXiv",
    primaryClass = "hep-ph",
    reportNumber = "NIKHEF-2014-007",
    doi = "10.1088/1475-7516/2014/07/039",
    journal = "JCAP",
    volume = "07",
    pages = "039",
    year = "2014"
}

@article{Jacobs:2014yca,
    author = "Jacobs, David M. and Starkman, Glenn D. and Lynn, Bryan W.",
    title = "{Macro Dark Matter}",
    eprint = "1410.2236",
    archivePrefix = "arXiv",
    primaryClass = "astro-ph.CO",
    doi = "10.1093/mnras/stv774",
    journal = "Mon. Not. Roy. Astron. Soc.",
    volume = "450",
    number = "4",
    pages = "3418--3430",
    year = "2015"
}

@article{Graesser:2011wi,
    author = "Graesser, Michael L. and Shoemaker, Ian M. and Vecchi, Luca",
    title = "{Asymmetric WIMP dark matter}",
    eprint = "1103.2771",
    archivePrefix = "arXiv",
    primaryClass = "hep-ph",
    reportNumber = "LA-UR-11-00565",
    doi = "10.1007/JHEP10(2011)110",
    journal = "JHEP",
    volume = "10",
    pages = "110",
    year = "2011"
}

@article{Fox:2008kb,
    author = "Fox, Patrick J. and Poppitz, Erich",
    title = "{Leptophilic Dark Matter}",
    eprint = "0811.0399",
    archivePrefix = "arXiv",
    primaryClass = "hep-ph",
    reportNumber = "FERMILAB-PUB-08-505-T",
    doi = "10.1103/PhysRevD.79.083528",
    journal = "Phys. Rev. D",
    volume = "79",
    pages = "083528",
    year = "2009"
}

@article{Joglekar:2019vzy,
    author = "Joglekar, Aniket and Raj, Nirmal and Tanedo, Philip and Yu, Hai-Bo",
    title = "{Relativistic capture of dark matter by electrons in neutron stars}",
    eprint = "1911.13293",
    archivePrefix = "arXiv",
    primaryClass = "hep-ph",
    reportNumber = "UCR-TR-2019-FLIP-NCC-1701-B",
    doi = "10.1016/j.physletb.2020.135767",
    journal = "Phys. Lett. B",
    volume = "809",
    pages = "135767",
    year = "2020"
}

@article{PierreAuger:2016ppv,
    author = "Aab, Alexander and others",
    collaboration = "Pierre Auger",
    title = "{A targeted search for point sources of EeV photons with the Pierre Auger Observatory}",
    eprint = "1612.04155",
    archivePrefix = "arXiv",
    primaryClass = "astro-ph.HE",
    reportNumber = "FERMILAB-PUB-16-655",
    doi = "10.3847/2041-8213/aa61a5",
    journal = "Astrophys. J. Lett.",
    volume = "837",
    number = "2",
    pages = "L25",
    year = "2017"
}

@article{Bhattacharjee:2025iip,
    author = "Bhattacharjee, Pooja and Robles, Sandra and Meighen-Berger, Stephan A. and Calore, Francesca",
    title = "{Can local white dwarfs constrain dark matter interactions?}",
    eprint = "2505.13629",
    archivePrefix = "arXiv",
    primaryClass = "hep-ph",
    reportNumber = "FERMILAB-PUB-25-0343-T, LAPTH-020/25",
    doi = "10.1088/1475-7516/2025/10/093",
    journal = "JCAP",
    volume = "10",
    pages = "093",
    year = "2025"
}

@article{Acevedo:2023xnu,
    author = "Acevedo, Javier F. and Leane, Rebecca K. and Santos-Olmsted, Lillian",
    title = "{Milky Way white dwarfs as sub-GeV to multi-TeV dark matter detectors}",
    eprint = "2309.10843",
    archivePrefix = "arXiv",
    primaryClass = "hep-ph",
    reportNumber = "SLAC-PUB-17741",
    doi = "10.1088/1475-7516/2024/03/042",
    journal = "JCAP",
    volume = "03",
    pages = "042",
    year = "2024"
}

@article{Bell:2021pyy,
    author = "Bell, Nicole F. and Dent, James B. and Sanderson, Isaac W.",
    title = "{Solar gamma ray constraints on dark matter annihilation to secluded mediators}",
    eprint = "2103.16794",
    archivePrefix = "arXiv",
    primaryClass = "hep-ph",
    doi = "10.1103/PhysRevD.104.023024",
    journal = "Phys. Rev. D",
    volume = "104",
    number = "2",
    pages = "023024",
    year = "2021"
}

@article{Launhardt:2002tx,
    author = "Launhardt, R. and Zylka, R. and Mezger, P. G.",
    title = "{The nuclear bulge of the galaxy. 3. Large scale physical characteristics of stars and interstellar matter}",
    eprint = "astro-ph/0201294",
    archivePrefix = "arXiv",
    doi = "10.1051/0004-6361:20020017",
    journal = "Astron. Astrophys.",
    volume = "384",
    pages = "112--139",
    year = "2002"
}
\bibliographystyle{h-physrev}

\appendix

\section{Derivation of the Burst Light Curve}
\label{a:lightcurve}

Here, we model the collapsing DM blob by its total mass $M_\chi$, characteristic radius $r_\chi$, and temperature $T_\chi$, and derive their coupled evolution during the annihilation burst.

For a uniform sphere, the mean gravitational potential energy per particle is $U_\chi=-3GM_\chi m_\chi/5r_\chi$. In virial equilibrium, the mean kinetic energy per particle $K_\chi=3T_\chi/2$ and $U_\chi$ satisfy $U_\chi=-2K_\chi$. Thus, the temperature and the mechanical energy per particle are $T_\chi=GM_\chi m_\chi/5r_\chi$ and $E_\chi=U_\chi+K_\chi=-3T_\chi/2$, which is negative, characteristic of a self-bound system. Drag force removes energy at the rate $dE_\chi/dt\sim -3(T_\chi-T_\star)/t_{\rm drag}$. Since $E_\chi=-3T_\chi/2$ this raises the temperature $T_\chi$. For velocity-independent $\left<\sigma v\right>_{\rm ann}$, each annihilation leaves $K_\chi$ unchanged and weakens (makes more positive) the $U_\chi$ of the survivors, so the differential change in the mechanical energy per particle is
$d E_{\rm ann}=+U_\chi dM_\chi/M_\chi$. After re-virialization, $dT_\chi/T_\chi=2dM_\chi/M_\chi$, and these imply
\begin{align}
    \frac{\dot{M}_\chi}{M_\chi}&=-\Gamma_{\rm ann}\,,\\
    \frac{\dot{T}_\chi}{T_\chi}&=-2\Gamma_{\rm ann}+\frac{2}{t_{\rm drag}(T_\chi)}\frac{T_\chi-T_\star}{T_\chi}\,.\label{eq:Tdot}\\
\end{align}
To account for both the $v_\chi\lesssim v_T$ and $v_\chi\gtrsim v_T$ regimes, we write $t_{\rm drag}\propto T_\chi^{-a}$, where $a=0,1/2,-3/2$ corresponds to $v_\chi\lesssim v_T$, $v_\chi\gtrsim v_T$, and $v_{\rm coh}\lesssim v_\chi\lesssim Av_{\rm coh}$ (form-factor-suppressed WD regime), respectively. The above combine into
\begin{align}
    \frac{d\ln(\Gamma_{\rm ann}t_{\rm drag})}{dt}=\frac{3-a-(2-a)\Gamma_{\rm ann}t_{\rm drag}}{t_{\rm drag}/2}\,.
\end{align}
There is a steady-state annihilation rate per drag time $\Gamma_{\rm ann}t_{\rm drag}$ that yields $d(\Gamma_{\rm ann}t_{\rm drag})/dt=0$, namely
\begin{align}
    \Gamma_{\rm ann}^*=\frac{3-a}{2-a}\frac{1}{t_{\rm drag}}\,.
\end{align}
This rate is an attractor for $a<2$.

In the simplest case $v_\chi\lesssim v_T$ ($a=0$) throughout, and the solution is
\begin{align}
    M_\chi= \frac{M_\chi^{\rm sg}}{\left(1+e^{\frac{t-t_{\rm half}}{t_{\rm drag}/6}}\right)^{1/4}}
\end{align}
where $t_{\rm half}$ is where the annihilation rate rises to $\Gamma_{\rm ann}=\Gamma_{\rm ann}^*/2$ for the first time, and is given by
\begin{align}
    t_{\rm half}\approx t_{\rm sg}+\frac{t_{\rm drag}}{6}\ln\left[\frac{\Gamma_{\rm ann}^*}{\Gamma_{\rm ann}(r_{\rm th})}\right]\,.
\end{align}
The burst light curve is
\begin{align}
    L_{\rm ann}=\Gamma_{\rm ann}M_\chi\approx \frac{3M_\chi^{\rm sg}}{2t_{\rm drag}}\frac{e^{\frac{t-t_{\rm half}}{t_{\rm drag}/6}}}{\left(1+e^{\frac{t-t_{\rm half}}{t_{\rm drag}/6}}\right)^{5/4}}\,.
\end{align}
It rises exponentially with $e$-folding time $t_{\rm drag}/6$ and decays exponentially with $e$-folding time $2t_{\rm drag}/3$, peaking at $L_{\rm ann}\approx 0.8M_\chi^{\rm sg}/t_{\rm drag}$.

For $v_\chi\gtrsim v_T$ ($a=1/2$), the $t_{\rm drag}\propto T_\chi^{-1/2}$ shortens as $T_\chi$ rises. After the peak, the annihilation rate reaches the attractor $\Gamma_{\rm ann}^*=(5/3)t_{\rm drag}^{-1}$. Eq.~\eqref{eq:Tdot} then gives $\dot{T}_\chi/T_\chi\approx -(4/3)t_{\rm drag}^{-1}$, which implies that the late-time evolution is a power law, with $T_\chi\propto t^{-2}$, $M_\chi\propto t^{-5/2}$, $L_{\rm ann}\propto t^{-7/2}$, rather than exponential.

For $v_{\rm coh}\lesssim v_\chi\lesssim Av_{\rm coh}$ $(a=-3/2)$, relevant for WD bursts, the annihilation settles on $\Gamma_{\rm ann}^*=(9/7)t_{\rm drag}^{-1}$ after the peak, which yields  $\dot{T}_\chi/T_\chi=-(4/7)t_{\rm drag}^{-1}$ by Eq.~\eqref{eq:Tdot}. Since $t_{\rm drag}^{-1}\propto T_\chi^{-3/2}$ for $a=-3/2$, this implies a post-peak blob cooling that is faster than exponential until $v_\chi$ drops below $v_{\rm coh}$. Beyond that the $a=1/2$ power law, described in the previous paragraph, takes over.

\section{Example Model}
\label{a:model}
Here we show that the required scattering and annihilation cross sections can be realized in a simple model. For illustration we use the \textit{reference} benchmark of Sec.~\ref{ss:WDbursts}: $m_\chi=5\PeV$, $\sigma_{\chi n}=5\times 10^{-43}\text{ cm}^2$, and $\left<\sigma v\right>_{\rm ann}=8\times 10^{-54}\text{ cm}^3/\text{s}$ in the benchmark WD. Many other realizations may be possible. Our aim is to identify the generic obstacles and one way around them.

The model must satisfy several conditions assumed in the main text. DM-nucleon scattering must be \textit{spin-independent} and \textit{contact}-like at momentum transfers $q\lesssim 100\MeV$. DM annihilation must be $s$-wave and proceed \textit{dominantly} into a mediator $\phi$ to which the host star is \textit{transparent}. Annihilation into SM final states must be a small fraction of the total. Finally, the mediator $\phi$ must decay into photons or neutrinos outside the star but before reaching the Earth.

We first argue that these requirements are difficult to satisfy with a single mediator. For the explosive annihilation scenario to work, the annihilation cross section must be suppressed relative to the scattering one. This can be achieved by introducing a relatively light vector mediator $V$ of mass $m_V$, with DM coupling $g_\chi$ and baryon coupling $g_B$, mediating the DM-nucleon scattering with cross section $\sigma_{\chi n}\sim  g_\chi^2g_B^2 m_n^2/(q^2+m_V^2)^2$. The same coupling gives an $s$-wave $\chi\bar{\chi}\rightarrow VV$, with cross-section $\left<\sigma v\right>_{\chi\bar{\chi}\rightarrow VV}\sim g_\chi^4/(8\pi m_\chi^2)$. Scattering at low momentum transfer is enhanced as $m_V^{-4}$, whereas annihilation at $\sqrt{s}=2m_\chi$ is not. The most economical possibility is that $V$ itself carries the annihilation energy out of the star.  However, by crossing symmetry, any interaction responsible for DM-nucleon scattering also allows $\chi\bar{\chi}$ to annihilate into quarks with cross section $\left<\sigma v\right>_{\chi\bar{\chi}\rightarrow q\bar{q}}\sim g_\chi^2g_B^2/(8\pi m_\chi^2)$. Requiring the quark channel not to exceed the total annihilation amounts to $m_V\lesssim (8\pi m_n^2m_\chi^2\left<\sigma v\right>_{\rm ann}/\sigma_{\chi n})^{1/4}=20\MeV$, which is subject to stringent supernova limits.

For this reason, we separate the two roles: one mediator handles scattering, and the other carries the annihilation energy out of the star. We consider
\begin{align}
    \mathcal{L}\supset &\bar{\chi}(i\slashed{\partial}-m_\chi)\chi+g_\chi S\bar{\chi}\chi-g_nS\bar{N}N-\frac{1}{2}m_S^2S^2\nonumber\\
    &-\phi\bar{\chi}(y_s+iy_p\gamma_5)\chi+\frac{\phi}{4\Lambda}F_{\mu\nu}F^{\mu\nu}-\frac{1}{2}m_\phi^2\phi^2\,.
\end{align}
Here the DM $\chi$ is a Dirac fermion, $S$ is a CP-even scalar that mediates DM-nucleon scattering, and $\phi$ is a scalar that carries the annihilation energy out of the star. The coupling $\phi F^2$ lets $\phi$ decay into photons, with an inverse decay lifetime $\tau_\phi^{-1}=m_\phi^3/(64\pi\Lambda^2)$. A $B-L$ vector in place of $\phi$ would yield neutrinos instead. 

For $q\ll m_S$, $S$ exchange gives spin-independent scattering, $\sigma_{\chi n}\sim g_\chi^2g_n^2\mu_n^2/\pi m_S^4$. For $y_sy_p\neq 0$, which requires CP violation in the dark sector, $\chi\bar{\chi}\rightarrow \phi\phi$ has an $s$-wave component. $\chi$ also annihilates to SM particles and $S$, but these are $p$-wave suppressed by $v_{\rm rel}^2\ll 1$. For $m_S,m_\phi\ll m_\chi$, the relevant cross sections are, up to $\mathcal{O}(1)$ factors
\begin{align}
    \left<\sigma v\right>_{\chi\bar{\chi}\rightarrow \phi\phi}&\sim \frac{y_s^2y_p^2}{8\pi m_\chi^2}+\frac{y_s^4v_{\rm rel}^2}{8\pi m_\chi^2}\,,\\ 
    \left<\sigma v\right>_{\chi\bar{\chi}\rightarrow S\phi}&\sim\frac{g_\chi^2y_p^2}{8\pi m_\chi^2}\,,\\ \left<\sigma v\right>_{\chi\bar{\chi}\rightarrow SS}&\sim \frac{g_\chi^4v_{\rm rel}^2}{8\pi m_\chi^2}\,,\\
    \left<\sigma v\right>_{\chi\bar{\chi}\rightarrow \text{SM}}&\sim \frac{g_\chi^2g_n^2v_{\rm rel}^2}{8\pi m_\chi^2}+\frac{y_p^2}{8\pi\Lambda^2}\,.
\end{align}
For $\chi\bar{\chi}\rightarrow \phi\phi$ to dominate with dominantly $s$-wave annihilation, we need $y_s^2v_{\rm rel}^2\lesssim y_p^2$ and $g_\chi\lesssim y_s$, with $v_{\rm rel}$ evaluated at $v_{\rm ann}$ during the burst.

The \textit{reference} benchmark, $\sigma_{\chi n}=5\times 10^{-43}\text{ cm}^2$ and $\left<\sigma v\right>_{\chi\bar{\chi}\rightarrow \phi\phi}=8\times 10^{-54}\text{ cm}^3/\text{s}$, can be achieved with $m_\phi=20\GeV$, $g_\chi=6\times 10^{-6}$, $g_n=1\times 10^{-4}$, $m_S=100\MeV$, $y_s=3\times 10^{-5}$, $y_p=7\times 10^{-7}$, and $\Lambda=2\times 10^{12}\GeV$. The resulting  $\chi\bar{\chi}$ annihilation branching ratios relative to $\phi\phi$ are $S\phi:SS:\text{SM}\approx 0.04:10^{-4}:0.05$. Both the star and the DM blob are transparent to $\phi$. The $\phi$ boost, decay lifetime, and decay length are $\gamma_\phi=m_\chi/m_\phi=3\times 10^5$,  $\tau_\phi=0.07\text{ s}$, and $\gamma_\phi\tau_\phi=30\text{ AU}$ (well outside the star, far shorter than the distance to the Galactic Center, and long enough to suppress the annihilation signal from the Sun).

\section{Comparison with Previous Work}

\subsection{Capture and Thermalization Rates}
\label{a:captureandthermalizationrates}

Our capture rate, Eq.~\eqref{eq:Gammacap}, agrees with previous work up to $\mathcal{O}(1)$ factors \cite{press1985capture,Bottino:2002pd,Bramante:2017xlb,Garani:2018kkd,Graham:2018efk,Janish:2019nkk,Acevedo:2019gre,Dasgupta:2019juq,Acevedo:2020gro,Ilie:2020nzp,Anzuini:2021lnv,Ellis:2021ztw,Steigerwald:2022pjo,Ganguly:2025ffb}.

Our estimate of the thermalization time inside the star, $t_{R_\star\rightarrow r_{\rm th}}$, agrees with previous work up to $\mathcal{O}(1)$ factors. However, the estimated time for the initial extended orbit to decay into the star, $t_{r_1\rightarrow R_\star}$, varies across the literature. Our result agrees with Refs.~\cite{Graham:2018efk,Janish:2019nkk,Acevedo:2020gro,Ganguly:2025ffb} up to $\mathcal{O}(1)$ factors and scales as $t_{r_1\rightarrow R_\star}\propto m_\chi^{3/2}$. Ref.~\cite{Acevedo:2019gre}'s Eq.~(13) agrees with our result, but their initial orbit radius/apastron is taken to be $r_0=2GM/\bar{v}^2$ (the printed expression is inverted, which appears to be a typo), which is the radius at which the gravitational potential equals the kinetic energy of the still unbound DM particle, rather than the apastron set by the energy lost in the first transit. With this choice, $t_{r_1\rightarrow R_\star}\propto m_\chi$. The later analysis of Ref.~\cite{Acevedo:2020gro} obtains the $t_{r_1\rightarrow R_\star}\propto m_\chi^{3/2}$ scaling. Ref.~\cite{Ellis:2021ztw} argues that this scaling should instead be $\propto m_\chi$. The conclusion follows when treating the fractional velocity loss per transit, $\epsilon\sim c_{\rm drag}\rho_\star\sigma_{\chi n}R_\star/m_\chi$, as independent of $m_\chi$. Their Eq.~(4.15) scales as $\propto m_\chi/\sqrt{(2-\epsilon)\epsilon}$. Expanding in $\epsilon\ll 1$ and substituting  $\epsilon\sim c_{\rm drag}\rho_\star\sigma_{\chi n}R_\star/m_\chi$ recovers the $\propto m_\chi^{3/2}$ scaling. The derivation in Ref.~\cite{Steigerwald:2022pjo} agrees with ours up to their Eq.~(B14), but the final step substitutes the initial semi-major axis $a_0=GM/\bar{\sigma}_v^2$, which again gives $t_{r_1\rightarrow R_\star}\propto m_\chi$.  There remain factors of $\mathcal{O}(1\text{-}100)$ differences, which could be attributed to different choices of the typical mass number $A$, nuclear form factor $F(q)$, and the definition of the thermal radius $r_{\rm th}$.

\subsection{Annihilation Fluxes and Detectability}
\label{a:annihilationcomparison}

Refs.~\cite{Leane:2021ihh,Nguyen:2022zwb,Bose:2021yhz} studied the capture-annihilation equilibrium counterpart of the NS signal of Sec.~\ref{ss:NSbursts}. They also assume that the DM annihilates into mediators that decay into photons \cite{Leane:2021ihh} and neutrinos \cite{Bose:2021yhz,Nguyen:2022zwb}. In both the capture-annihilation equilibrium and the bursting cases, the time-averaged luminosity of a star is set by its DM capture rate. Their predicted fluxes should therefore extend to annihilation cross sections far below the capture-annihilation threshold, down to the BH formation threshold of Eq.~\eqref{eq:BH}, provided the astrophysical assumptions match and self-gravitation is reached within the stellar lifetime.

Refs.~\cite{Leane:2021ihh,Nguyen:2022zwb} assume that the captured DM is spread over the entire volume of the star whose radius is $R_\star$, whereas here we assume that the DM settles on a Boltzmann distribution $\rho_\chi\propto e^{-r^2/r_{\rm th}^2}$ with $r_{\rm th}\ll R_\star$. Ref.~\cite{Leane:2021ihh} treats this assumption as a conservative choice; Ref.~\cite{Nguyen:2022zwb} follows Ref.~\cite{Leane:2021tjj}, where the assumption that the captured DM spreads over the stellar volume is more appropriate because thermalization in Jupiter is significantly longer. The choice of the DM blob radius does not affect the total annihilation rate, which is fixed by the DM capture rate in a capture-annihilation equilibrium, but a larger blob radius increases the self-gravitation mass threshold $M_\chi^{\rm sg}$ by a factor of $R_\star^3/r_{\rm th}^3$, making it essentially unreachable: the DM blob then self-gravitates only when its mass becomes $\sim M_\odot$.

Our NS geometric capture rate in the solar neighborhood is $\sim 30\text{ g/s}=2\times 10^{25}\text{ GeV/s}$. This agrees within an $\mathcal{O}(1)$ factor with Ref.~\cite{Nguyen:2022zwb}'s Fig.~3 and a slight extrapolation of Ref.~\cite{Leane:2021ihh}'s Fig.~2. At population level, our estimated total capture rate by NSs within $r=0.1\text{-}100\text{ pc}$ of Sgr A$^*$ is $1\times 10^{35}(4\times 10^{36})\GeV/\text{s}$ for $\gamma=1(3/2)$, which agrees within a factor of 1.5 with those quoted in Sec.~III~D of Ref.\cite{Leane:2021ihh}. Our annihilation fluxes from NSs, Eqs~\eqref{eq:Phiextended} and \eqref{eq:Phipoint}, also agree within $\mathcal{O}(1)$ with Ref.~\cite{Leane:2021ihh}'s predictions as shown in their Fig.~4. This small difference can be attributed to the differences in the assumed NS population. Ref.~\cite{Nguyen:2022zwb}, which assumes the same stellar population of Ref.~\cite{Leane:2021ihh}, found fluxes, as shown in their Fig.~5, that are about three orders of magnitude larger than Ref.~\cite{Leane:2021ihh}'s.

Ref.~\cite{Bose:2021yhz} takes the signal exceeding the background within an angular window $\sim 0.7^\circ(E_\nu/\TeV)^{-0.6}$ around Sgr A$^*$ as the criterion for detection. At PeV energies this angular window is about $0.01^\circ$ and the background inside amounts to about $10^{-6}$ events per decade. In that case detection is limited by fluence rather than background.

\clearpage

\end{document}